\RequirePackage{fix-cm}
\documentclass[onecolumn]{svjour3}
\smartqed
\usepackage[utf8]{inputenc}
\usepackage[T1]{fontenc}
\usepackage{graphicx}
\usepackage{bm}
\usepackage{mathbbol}
\usepackage{nicefrac}
\usepackage{braket}
\usepackage{calrsfs}
\usepackage{amssymb,amsmath,amsfonts}
\usepackage{cite}
\usepackage{booktabs}
\usepackage{verbatim}
\usepackage[hidelinks]{hyperref}
\usepackage{tikz}

\DeclareMathAlphabet{\mathcal}{OMS}{cmsy}{m}{n}
\SetMathAlphabet{\mathcal}{bold}{OMS}{cmsy}{b}{n}

\begin{document}

\title{Phase-controlled suppression and reversal of the Braess paradox in continuous-time quantum walks}
\titlerunning{Phase-controlled suppression and reversal of the Braess paradox in CTQWs}

\author{Rodrigo O. de Paula  \and Edgard P. M. Amorim}

\institute{R. O. de Paula  \at
Departamento de F\'isica, Universidade do Estado de Santa Catarina, 89219-710, Joinville, SC, Brazil\\
                           \and
           E. P. M. Amorim \at
Departamento de F\'isica, Universidade do Estado de Santa Catarina, 89219-710, Joinville, SC, Brazil\\
                           \email{edgard.amorim@udesc.br}
}

\date{Received: date / Accepted: date}

\maketitle

\begin{abstract}

The Braess paradox describes the counterintuitive deterioration of network performance following the addition of an apparently beneficial connection. We investigate a coherent quantum analogue based on a continuous-time quantum walk on a four-vertex diamond graph with a phase-controlled shortcut. Transport is quantified by an arrival flux, defined as the target probability at its first local maximum divided by the corresponding arrival time. We derive the shortcut-free dynamics analytically and obtain the exact characteristic polynomial of the phase-controlled Hamiltonian. Low-order Hamiltonian moments reveal complementary roles of the shortcut phase in closed-loop spectral
properties and open source--target dynamics. For a diamond with equal outer hopping strengths, a purely imaginary shortcut restores spectral reflection symmetry without recovering perfect transfer, as revealed by a Krylov-space analysis that identifies an inaccessible zero-energy state. Numerical phase optimization identifies an extended phase-locking region at $\theta=3\pi/2$, encompassing approximately $79\%$ of the sampled parameter pairs with nonvanishing shortcut strength. Outside this region, distinct optimization mechanisms emerge, including the selection of later temporal maxima with higher transfer probabilities. The first-maximum selection rule can also generate discontinuities in the phase dependence of the arrival time and flux despite the smooth underlying unitary dynamics.
Global parameter maps distinguish partial suppression and reversal of the Braess penalty from the enhancement of an already beneficial shortcut. These results establish that coherent phase engineering can overcome connectivity-induced
transport degradation without removing the additional edge or modifying its hopping strength.

\end{abstract}

\section{Introduction}\label{sec:intro}

The Braess paradox is a canonical example of the fact that increasing the connectivity of a network does not necessarily improve its performance. In its classical formulation, selfish agents select routes that minimize their individual travel costs, and the resulting Wardrop equilibrium may be globally inefficient. The addition of a new low-cost edge can then redistribute the flow in such a way that the equilibrium travel cost increases, despite the increased connectivity of the network~\cite{Wardrop1952,Braess1968,Braess2005,Roughgarden2002}. Controlled route-choice experiments have provided behavioral support for this equilibrium mechanism, showing that participants can move toward the equilibrium routes of the augmented network even when the added connectivity reduces their payoff~\cite{Rapoport2009}. The paradox has subsequently been discussed in transportation networks, power grids, mechanical and electrical systems, and mesoscopic transport~\cite{Youn2008,Cohen1991,Pala2012,Schafer2022}.

Quantum systems provide a conceptually different route to Braess-like behavior. In a coherent network there are no selfish agents and no Wardrop equilibrium; transport is instead determined by the interference of probability amplitudes associated with different paths. Nevertheless, the same topological operation---the addition of an extra connection---may reduce a suitable transport figure of merit. In mesoscopic quantum transport, additional
connections have been shown to reduce conductance through quantum scattering and interference, providing coherent analogues of the Braess effect~\cite{Pala2012,Sousa2013}. Braess-like effects have also been considered in entanglement-distribution networks~\cite{Banerjee2021}, quantum routing games~\cite{Solmeyer2018}, and phase-coherent three-arm devices~\cite{Zhitlukhina2017}. These works demonstrate that the term ``quantum Braess paradox'' encompasses physically distinct mechanisms, making it important to specify both the dynamics and the transport metric used in each realization.

Continuous-time quantum walks (CTQWs) provide a natural framework for coherent transport on graphs~\cite{Farhi1998,Mulken2011}. The vertices span a localized basis, while the graph connectivity and hopping amplitudes are encoded directly in the Hamiltonian. Quantum transport can be engineered through different and often complementary resources, including the preparation of the initial state, the graph topology, and the strengths of the hopping amplitudes. In particular, delocalized initial states can substantially enhance state-transfer fidelity in quantum walks~\cite{Engster2024}, while local modulation of real edge weights provides direct control over vertex occupation probabilities in weighted CTQWs~\cite{VieiraAmorim2026}. Local defects provide a closely related route to transport control: single-point position and transition defects can strongly modify CTQW propagation~\cite{LiWang2015}, while time-dependent alternation between individually unfavorable hopping configurations can generate Parrondo-type transport enhancement~\cite{Ximenes2024}.

A further degree of control becomes available when hopping amplitudes acquire complex phases, giving rise to chiral quantum walks. Breaking time-reversal symmetry has been shown to enhance coherent transport~\cite{Zimboras2013}, while subsequent studies have established complex edge phases as genuine degrees of freedom for controlling CTQW dynamics and modifying the correspondence between classical and quantum walks~\cite{Lu2016,Frigerio2021}.

Phase-controlled hopping has been exploited to suppress probability transfer to selected vertices~\cite{Sett2019}, achieve directional information transfer~\cite{Khalique2021}, and optimize transport on graphs~\cite{Frigerio2022}.
Complex hopping defects have also been combined with delocalized initial states and Parrondo-type alternation protocols to enhance spreading and control directional transport~\cite{Cordeiro2026}. Related developments include directed quantum-walk dynamics~\cite{Chaves2023}, quantum-information routing~\cite{Bottarelli2023}, and the use of complex phases to overcome sedentary dynamics and generate swift chiral quantum walks~\cite{FrigerioParis2023}.

Of particular relevance to the present work, phase optimization has been shown to enhance first-maximum transport on loop-containing graphs~\cite{Annoni2024}. On such graphs, physical observables depend on gauge-invariant combinations of edge phases, which may be interpreted as discrete Peierls or Aharonov--Bohm phases associated with the accumulated synthetic flux around closed cycles~\cite{Peierls1933,AharonovBohm1959,Frigerio2021}. This gauge-invariant viewpoint has also been connected to closed-walk interference and Krylov-space dynamics~\cite{Annoni2024,Luppi2026}.

Here we focus specifically on the elementary four-vertex diamond motif underlying the Braess construction. Two alternative two-step paths connect a source $\ket{s}$ to a target $\ket{t}$ through intermediate vertices $\ket{v}$ and $\ket{w}$. An additional edge between $\ket{v}$ and $\ket{w}$ acts as the Braess shortcut. The central question is not whether phases can generically enhance quantum transport, but rather whether the phase of the very edge that produces Braess-like degradation can be used to control that degradation. We therefore separate three situations: the original diamond without the shortcut, the diamond with a real shortcut, and the same diamond with an optimized complex shortcut.

Our analysis combines exact spectral and dynamical results with numerical first-maximum optimization. We first derive the shortcut-free dynamics and its arrival flux, including a controlled expansion around the balanced diamond, i.e., with equal outer hopping strengths. We then obtain the exact characteristic polynomial of the phase-controlled Hamiltonian and relate the phase dependence of the spectrum and the source--target dynamics to closed and open walks on the graph through low-order Hamiltonian moments.

The analytical solutions for the balanced diamond demonstrate that spectral reflection symmetry does not necessarily imply restoration of the shortcut-free dynamics or perfect transfer. A complementary Krylov-space analysis identifies the underlying geometrical restriction on source--target transport, while the exact symmetries of the model constrain the phase-optimization landscape and account for the occurrence of symmetry-related optimal phases.

Finally, we investigate the phase dependence of the arrival flux throughout the parameter space. We identify an extended phase-locking region at $\theta=3\pi/2$, characterize qualitatively distinct nonlocked optimization mechanisms, and show how changes in the structure of the temporal extrema can generate discontinuities in the arrival time and the corresponding arrival flux. A systematic parameter-space scan, combined with dimensionless flux ratios, allows us to distinguish partial suppression, complete suppression, and reversal of the Braess penalty from the enhancement of a shortcut that is already beneficial.

The remainder of this paper is organized as follows. Section~\ref{sec:model} introduces the phase-controlled diamond graph and the first-maximum arrival flux used to quantify transport. Section~\ref{sec:reference} establishes the shortcut-free reference dynamics, while Sec.~\ref{sec:shortcut} analyzes the effect of the complex Braess shortcut, including its spectral and phase-dependent properties. Section~\ref{sec:optimization} addresses phase optimization and identifies regimes of suppression and reversal of the Braess-like transport degradation. In Sec.~\ref{sec:classical}, we relate the present coherent mechanism to the classical Braess paradox. Finally, Sec.~\ref{sec:discussion} discusses the broader implications of the results, and Sec.~\ref{sec:conclusions} summarizes our main conclusions.

\section{Model and transport measure}\label{sec:model}

In this section, we establish the quantum-walk model and the transport measure used throughout the work. We first introduce the continuous-time quantum walk on the four-vertex diamond graph, specifying the real hoppings along the two source-to-target paths, the complex hopping associated with the central shortcut, and the parameter controlling the imbalance between the real hoppings. We then define the first-maximum arrival flux as our transport figure of merit and introduce the quantities used to compare the shortcut-free, real-shortcut, and phase-optimized configurations. These definitions provide the framework for identifying Braess-like transport degradation and distinguishing its phase-induced suppression from its complete reversal.

\subsection{Continuous-time quantum walk on the diamond graph}

Continuous-time quantum walks provide a natural framework for coherent transport on networks, since the graph connectivity and hopping amplitudes are encoded directly in the Hamiltonian governing the dynamics~\cite{Farhi1998,Mulken2011}. This framework is particularly suited to the present problem because the diamond graph combines two alternative source-to-target paths with a shortcut-generated loop structure, allowing the effects of connectivity and phase-controlled quantum interference on transport to be examined within the same minimal model~\cite{Zimboras2013,Annoni2024}.

To describe the dynamics explicitly, we adopt units with $\hbar=1$, so that the CTQW state evolves according to the Schr\"odinger equation,
\begin{equation}
 i\frac{d}{dt}\ket{\psi(t)}= H\ket{\psi(t)},
\label{eq:schrodinger}
\end{equation}
whose formal solution is
\begin{equation}
 \ket{\psi(t)}=e^{-iHt}\ket{\psi(0)}.
 \label{eq:psit}
\end{equation}
The initial state is localized at the source, $\ket{\psi(0)}=\ket{s}$, and transport is monitored at the target $\ket{t}$ through
\begin{equation}
 P_t(t)=\left|\bra{t}e^{-iHt}\ket{s}\right|^2.
 \label{eq:Pt}
\end{equation}

\begin{figure}[h]
\centering
\begin{tikzpicture}[scale=1.0, every node/.style={font=\small}]
    \node[circle, draw, minimum size=0.75cm] (s) at (0,0) {$\ket{s}$};
    \node[circle, draw, minimum size=0.75cm] (v) at (1.9,1.0) {$\ket{v}$};
    \node[circle, draw, minimum size=0.75cm] (w) at (1.9,-1.0) {$\ket{w}$};
    \node[circle, draw, minimum size=0.75cm] (t) at (4.0,0) {$\ket{t}$};
    \draw[thick] (s) -- node[pos=0.45, above left] {$a$} (v);
    \draw[thick] (s) -- node[pos=0.45, below left] {$b$} (w);
    \draw[thick] (v) -- node[pos=0.55, above right] {$b$} (t);
    \draw[thick] (w) -- node[pos=0.55, below right] {$a$} (t);
    \draw[thick] (w)-- node[midway, right]
    {$\varepsilon e^{i\theta}$} (v);
\end{tikzpicture}
\caption{Four-vertex diamond graph. The source $\ket{s}$ and target $\ket{t}$ are connected by two alternative two-step paths with real hoppings $a$ and $b$. The extra edge between $\ket{v}$ and $\ket{w}$ is the Braess shortcut, whose complex hopping amplitudes are defined in Eq.~\eqref{eq:Hgeneral}}
\label{fig:diamond}
\end{figure}
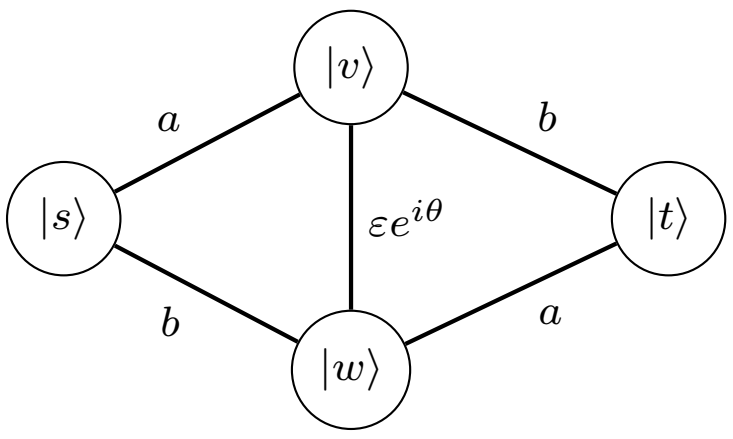

Figure~\ref{fig:diamond} shows the four-vertex diamond considered throughout this work. The outer edges have real hopping amplitudes $a$ and $b$, while the additional link between the intermediate vertices is modeled by $\varepsilon e^{i\theta}$. 

In the ordered basis $\{\ket{s},\ket{v},\ket{w},\ket{t}\}$, the Hamiltonian is
\begin{equation}
H(a,b,\varepsilon,\theta)=
\begin{pmatrix}
 0 & a & b & 0\\
 a & 0 & \varepsilon e^{i\theta} & b\\
 b & \varepsilon e^{-i\theta} & 0 & a\\
 0 & b & a & 0
\end{pmatrix}.
\label{eq:Hgeneral}
\end{equation}
The conjugate amplitudes in the two directions of the shortcut guarantee Hermiticity. The shortcut is absent when $\varepsilon=0$. The phases $\theta=0$ and $\theta=\pi$ correspond to positive and negative real shortcut amplitudes, respectively, whereas $\theta\notin\{0,\pi\}$ introduces a genuinely complex hopping amplitude. Varying $\theta$ provides a means of controlling quantum interference without changing the graph topology.

The only physically relevant shortcut phase in the restricted family of Eq.~\eqref{eq:Hgeneral} is $\theta$. Indeed, keeping all four outer hoppings real and positive fixes the local gauge freedom up to an overall phase. Equivalently, the two triangular loops carry opposite oriented loop phases $\pm\theta$. Thus, varying $\theta$ changes a gauge-invariant interference condition rather than merely changing the phase convention of the vertex basis.

We normalize the sum of the two outer hopping strengths to unity,
\begin{equation}
 a=\frac12+\delta,\qquad
 b=\frac12-\delta,
 \qquad |\delta|<\frac12,
 \label{eq:delta-param}
\end{equation}
so that $a+b=1$. The parameter $\delta$ controls the imbalance between the two hoppings, while $\varepsilon$ is measured in the same energy units. The balanced diamond corresponds to $\delta=0$.

\subsection{First-maximum arrival flux}

We define the arrival time $\tau$ as the earliest positive time at which the target probability $P_t(t)$ exhibits a strict local maximum. For a nondegenerate maximum, this condition reads
\begin{equation}
 \left.\frac{dP_t(t)}{dt}\right|_{t=\tau}=0,
 \qquad
 \left.\frac{d^2P_t(t)}{dt^2}\right|_{t=\tau}<0.
 \label{eq:tau-def}
\end{equation}
Stationary points that do not correspond to local
maxima are excluded. The corresponding arrival flux is
\begin{equation}
 \Phi(\delta,\varepsilon,\theta)=\frac{P_t(\tau)}{\tau}.
 \label{eq:flux}
\end{equation}
Here, the arrival flux is an operational transport figure of merit that quantifies the average rate of probability transfer to the target up to its first local maximum, rather than the instantaneous quantum probability current. Since $P_t(0)=0$, the arrival flux can equivalently be expressed as
\begin{equation}
 \Phi=\frac{1}{\tau}\int_0^\tau
 \frac{dP_t(t)}{dt}\,dt.
\end{equation}
Thus, $\Phi$ quantifies the time-averaged net probability current into the target up to its first local maximum, combining transfer probability and transfer speed in a single figure of merit. The restriction to the first maximum limits the influence of late-time recurrences on the assessment of transport performance, a consideration that is particularly relevant in coherent transport problems~\cite{Annoni2024}.

Our definition deliberately retains the first local maximum even when its probability is small, rather than imposing a minimum probability threshold before a maximum is regarded as a relevant transport event. While such a threshold can be useful when the primary objective is high-fidelity state transfer~\cite{Annoni2024}, here a small first maximum carries relevant dynamical information of its own. In particular, it indicates that the earliest coherent contribution reaching the target undergoes nearly destructive interference, so that only a small probability is transferred during the first arrival event, even if a substantially larger recurrence occurs at a later time. Discarding such a maximum would therefore remove precisely the interference-induced suppression that the present transport measure is intended to capture. Moreover, the arrival flux $\Phi=P_t(\tau)/\tau$ already penalizes a weak first arrival through its small value of $P_t(\tau)$, without requiring an additional probability threshold. For some parameter values, these early maxima may be too small to be clearly resolved on the scale of the probability plots, but they are nevertheless included in the calculation of $\tau$ and $\Phi$.

To separate the effect of adding the shortcut from
that of controlling its phase, we introduce
\begin{align}
 \Phi_{\rm ref}(\delta)
 &\equiv \Phi(\delta,0,0),\\
 \Phi_{\rm B}(\delta,\varepsilon)
 &\equiv \Phi(\delta,\varepsilon,0),\\
 \Phi_{\rm opt}(\delta,\varepsilon)
 &\equiv \sup_{0\leq\theta<2\pi}
 \Phi(\delta,\varepsilon,\theta).
 \label{eq:threefluxes}
\end{align}
Whenever the supremum is attained, any maximizing phase is denoted by $\theta_{\rm opt}$. Throughout the numerical analysis, $\Phi_{\rm opt}$ and $\theta_{\rm opt}$ denote numerical estimates of the optimal flux and its associated phase, respectively.

The three associated dimensionless ratios are
\begin{equation}
 \eta_{\rm B}=\frac{\Phi_{\rm B}}{\Phi_{\rm ref}},\qquad
 \eta_{\theta}=\frac{\Phi_{\rm opt}}{\Phi_{\rm B}},\qquad
 \eta_{\rm T}=\frac{\Phi_{\rm opt}}{\Phi_{\rm ref}},
 \label{eq:etas}
\end{equation}
and satisfy the exact identity $\eta_{\rm T}=\eta_{\rm B}\eta_\theta$. Since the real shortcut ($\theta=0$) belongs to the optimization domain, phase optimization necessarily satisfies $\Phi_{\rm opt}\geq\Phi_{\rm B}$ and, consequently, $\eta_\theta\geq1$.

A Braess-like penalty occurs when $\eta_{\rm B}<1$. Within this region, phase optimization may leave the penalty unchanged, partially suppress it, completely recover the shortcut-free performance, or reverse the penalty by producing a flux larger than that of the reference diamond. Conversely, when $\eta_{\rm B}>1$, the real shortcut is already beneficial, and phase optimization may further enhance its performance.

Table~\ref{tab:transport-regimes} summarizes the different transport regimes in terms of both the arrival fluxes and their dimensionless ratios. The first four regimes correspond to an initial Braess penalty and distinguish the possible outcomes of phase optimization, ranging from the persistence of the penalty to its reversal. The last two regimes correspond to configurations in which the real shortcut is either neutral or beneficial. This classification provides a framework for interpreting the phase-optimization results and the global transport landscape presented below.

\begin{table}[htbp]
\centering
\caption{Classification of transport regimes in terms of the arrival fluxes and the dimensionless ratios ($\eta_{\rm B}$, $\eta_\theta$, and $\eta_{\rm T}$). The first four regimes represent an initial Braess penalty ($\Phi_{\rm B}<\Phi_{\rm ref}$), whereas the last two exhibit no such penalty ($\Phi_{\rm B}\geq\Phi_{\rm ref}$)}
\label{tab:transport-regimes}
\renewcommand{\arraystretch}{1.4}
\begin{tabular}{llccc}
\hline
Transport regime & Flux conditions
& $\eta_{\rm B}$ & $\eta_\theta$ & $\eta_{\rm T}$ \\
\hline
Unsuppressed Braess penalty
& $\Phi_{\rm B}=\Phi_{\rm opt}<\Phi_{\rm ref}$
& $<1$ & $=1$ & $<1$ \\
Partial suppression
& $\Phi_{\rm B}<\Phi_{\rm opt}<\Phi_{\rm ref}$
& $<1$ & $>1$ & $<1$ \\
Complete recovery
& $\Phi_{\rm B}<\Phi_{\rm opt}=\Phi_{\rm ref}$
& $<1$ & $>1$ & $=1$ \\
Braess reversal
& $\Phi_{\rm B}<\Phi_{\rm ref}<\Phi_{\rm opt}$
& $<1$ & $>1$ & $>1$ \\
\hline
Neutral real shortcut
& $\Phi_{\rm B}=\Phi_{\rm ref}\leq\Phi_{\rm opt}$
& $=1$ & $\geq1$ & $\geq1$ \\
Initially beneficial shortcut
& $\Phi_{\rm ref}<\Phi_{\rm B}\leq\Phi_{\rm opt}$
& $>1$ & $\geq1$ & $>1$ \\
\hline
\end{tabular}
\end{table}

\section{Shortcut-free diamond}\label{sec:reference}

Having defined the transport measure and the criteria used to identify Braess-like degradation, we first establish the shortcut-free diamond as the reference configuration against which the effect of the additional connection will be assessed. Besides providing the baseline arrival flux $\Phi_{\rm ref}$, this limit is analytically tractable and makes it possible to isolate how the imbalance between the real hoppings $a$ and $b$ affects transport before introducing the complex shortcut.

Setting $\varepsilon=0$ in Eq.~\eqref{eq:Hgeneral}, define
\begin{equation}
 \Sigma=a+b,\qquad \Delta=a-b.
 \label{eq:sigmadelta}
\end{equation}
Introducing the symmetric and antisymmetric combinations
\begin{equation}
 \ket{S_\pm}=\frac{\ket{s}\pm\ket{t}}{\sqrt2},
 \qquad
 \ket{M_\pm}=\frac{\ket{v}\pm\ket{w}}{\sqrt2},
 \label{eq:SMbasis}
\end{equation}
the shortcut-free Hamiltonian separates into two independent two-level sectors,
\begin{align}
 H_0\ket{S_+}&=\Sigma\ket{M_+}, &
 H_0\ket{M_+}&=\Sigma\ket{S_+},\\
 H_0\ket{S_-}&=\Delta\ket{M_-}, &
 H_0\ket{M_-}&=\Delta\ket{S_-}.
\end{align}
It follows that
\begin{equation}
 \bra{t}e^{-iH_0t}\ket{s} =\frac12\left[\cos(\Sigma t)-\cos(\Delta t)\right],
 \label{eq:A0}
\end{equation}
and therefore
\begin{equation}
 P_t^{(0)}(t) =\frac14\left[\cos(\Sigma t)-\cos(\Delta t)\right]^2=\sin^2(at)\sin^2(bt).
 \label{eq:P0}
\end{equation}
The nontrivial extrema obey
\begin{equation}
 \Sigma\sin(\Sigma\tau_0) =\Delta\sin(\Delta\tau_0).
 \label{eq:tau0-general}
\end{equation}
For generic $a/b$, this condition is transcendental. Perfect transfer is possible if and only if the two sine
factors in Eq.~\eqref{eq:P0} can simultaneously reach unit magnitude, which requires $a/b=(2m+1)/(2n+1)$, with $m,n\in\{0,1,2,\ldots\}$. For unequal positive hoppings, however, perfect transfer can only occur at a maximum subsequent to the first one.

\begin{figure}[h]
\centering
\includegraphics[width=0.60\linewidth]{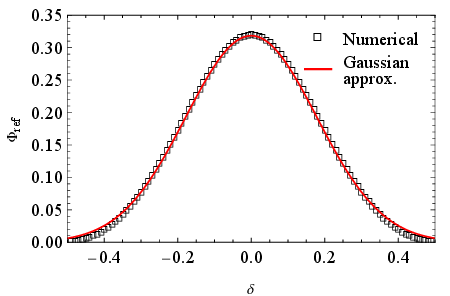}
\caption{Shortcut-free arrival flux $\Phi_{\rm ref}$ as a function of the hopping imbalance $\delta$. Open squares denote the numerical evaluation of the first-maximum flux, whereas the solid line represents the Gaussian approximation given by Eq.~\eqref{eq:gaussian}}
\label{Fig2}
\end{figure}

Using Eq.~\eqref{eq:delta-param}, $\Sigma=1$ and $\Delta=2\delta$, giving
\begin{equation}
 P_t^{(0)}(t,\delta)=\frac14\left[\cos t-\cos(2\delta t)\right]^2,
 \label{eq:P0delta}
\end{equation}
and
\begin{equation}
 \sin\tau_0=2\delta\sin(2\delta\tau_0).
 \label{eq:tau0delta}
\end{equation}
At the balanced point $\delta=0$,
\begin{equation}
 P_t^{(0)}(t,0)=\sin^4\left(\frac{t}{2}\right),
 \qquad
 \tau_0=\pi,
 \qquad
 \Phi_{\rm ref}(0)=\frac1\pi.
 \label{eq:balanced-reference}
\end{equation}
Close to the balanced point, the first-maximum time and probability admit the expansions
\begin{align}
 \tau_0(\delta)&=\pi\left(1-4\delta^2\right)+O(\delta^4),\\
 P_t^{(0)}(\tau_0,\delta)&=1-2\pi^2\delta^2+O(\delta^4),
 \label{eq:small-delta}
\end{align}
which lead to
\begin{equation}
 \Phi_{\rm ref}(\delta)=\frac1\pi\left[1-(2\pi^2-4)\delta^2\right]+O(\delta^4).
 \label{eq:Phi-ref-expansion}
\end{equation}
A Gaussian approximation with the same local curvature,
\begin{equation}
 \Phi_{\rm ref}(\delta)
 \simeq \frac1\pi
 \exp\!\left[-\frac{\delta^2}{2\sigma^2}\right],
 \qquad
 \sigma=\frac{1}{\sqrt{4\pi^2-8}}\simeq0.1782,
 \label{eq:gaussian}
\end{equation}
provides a convenient description of the region of high arrival flux around $\delta=0$. The analytically derived width $\sigma\simeq0.1782$ is close to the numerical best-fit value $\sigma_{\rm fit}\simeq0.1766$. The small difference is expected because Eq.~\eqref{eq:gaussian} matches the local curvature at the maximum, whereas the numerical fit accounts for the behavior of $\Phi_{\rm ref}(\delta)$ over a finite interval of $\delta$, as shown in Fig.~\ref{Fig2}.

\section{Phase-controlled Braess shortcut}\label{sec:shortcut}

With the shortcut-free dynamics established as a reference, we now introduce the central connection and examine how its complex hopping modifies coherent transport. The shortcut changes not only the connectivity of the graph but also the interference structure through the phase $\theta$, which therefore provides an additional control parameter absent from the reference system. We first characterize these effects at the spectral level and then relate their phase dependence to the interfering walks generated by the triangular loops.

In the basis of Eq.~\eqref{eq:SMbasis}, ordered as $\{\ket{S_+},\ket{M_+},\ket{S_-},\ket{M_-}\}$, the full Hamiltonian becomes
\begin{equation}
H=
\begin{pmatrix}
 0 & \Sigma & 0 & 0\\
 \Sigma & \varepsilon\cos\theta & 0 & -i\varepsilon\sin\theta\\
 0 & 0 & 0 & \Delta\\
 0 & i\varepsilon\sin\theta & \Delta & -\varepsilon\cos\theta
\end{pmatrix}.
\label{eq:HSM}
\end{equation}
The shortcut therefore has two distinct effects. Its real component shifts the effective energies of $\ket{M_+}$ and $\ket{M_-}$ with opposite signs, while its imaginary component mixes the symmetric and antisymmetric middle-node sectors.

The exact characteristic polynomial is
\begin{align}
 f(\lambda)=&\,\lambda^4
 -\left(\Sigma^2+\Delta^2+\varepsilon^2\right)\lambda^2
 -\left(\Sigma^2-\Delta^2\right)\varepsilon\cos\theta\,\lambda
 +(\Sigma\Delta)^2.
 \label{eq:charpoly-general}
\end{align}
For the normalized parametrization of Eq.~\eqref{eq:delta-param}, this becomes
\begin{equation}
 f(\lambda)=
 \lambda^4-
 (1+4\delta^2+\varepsilon^2)\lambda^2
 -\varepsilon(1-4\delta^2)\cos\theta\,\lambda
 +4\delta^2.
 \label{eq:charpoly-delta}
\end{equation}
Two features are worth emphasizing. First, Hermiticity of Eq.~\eqref{eq:Hgeneral} guarantees a real spectrum for all parameters. Second, the term odd in $\lambda$ is proportional to $\cos\theta$. Hence $\cos\theta=0$ restores spectral reflection symmetry, $f(-\lambda)=f(\lambda)$, but this property alone does not imply that the dynamics coincides with the shortcut-free walk. A derivation of the characteristic polynomial, together with the
exact source--target resolvent and its spectral-weight interpretation, is provided in Appendix~\ref{app:charpoly}.

The phase dependence can also be read directly from short walks on the graph. Expanding the propagator,
\begin{equation}
 A_{s\to t}(t)=\sum_{m=0}^{\infty}\frac{(-it)^m}{m!}\bra{t}H^m\ket{s},
 \label{eq:moment-expansion}
\end{equation}
shows that $\bra{t}H^m\ket{s}$ is the coherent sum of all $m$-step walks from the source to the target. Since the source and target are at graph distance two,
\begin{align}
 \bra{t}H^2\ket{s}&=2ab,\\
 \bra{t}H^3\ket{s}&=\varepsilon\left(a^2e^{-i\theta}+b^2e^{i\theta}\right)\nonumber\\
 &=\varepsilon\left[(a^2+b^2)\cos\theta+i(b^2-a^2)\sin\theta\right].
 \label{eq:open-moments}
\end{align}
The shortcut therefore first enters the open source--target walk expansion at third order. The same geometry appears in the closed third moment: the two triangles created by the shortcut give
\begin{equation}
 \operatorname{Tr} H^3=12ab\,\varepsilon\cos\theta=3\varepsilon(1-4\delta^2)\cos\theta.
 \label{eq:TrH3}
\end{equation}
Consequently, the odd term in Eq.~\eqref{eq:charpoly-delta} is exactly $-[\operatorname{Tr}H^3/3]\lambda$. Spectral reflection symmetry at $\cos\theta=0$ can thus be understood as the cancellation of the net three-step closed-walk contribution, rather than as the disappearance of the shortcut from the dynamics.

The corresponding short-time target probability is
\begin{align}
 P_t(t) &=a^2b^2t^4 +\frac{ab\varepsilon(b^2-a^2)}{3}\sin\theta\,t^5+O(t^6)\nonumber\\
 &=a^2b^2t^4-\frac{2}{3}ab\varepsilon\delta\sin\theta\,t^5+O(t^6).
 \label{eq:short-time-P}
\end{align}
For $\delta>0$, the leading phase-sensitive correction is enhanced when $\sin\theta<0$, whereas the opposite sign of $\delta$ favors the opposite phase sector. This local expansion provides an analytical indication of the phase sector favored at short times, but does not determine the global first-maximum optimum. As shown below, the optimal phase may even lie outside the short-time favored sector. At the balanced point the $O(t^5)$ chiral term vanishes, although the shortcut still modifies the higher-order dynamics. We specialize below to the normalized balanced case $a=b=1/2$. Closed-form expressions retaining an arbitrary balanced outer hopping, $a=b=g$, are collected in Appendix~\ref{app:balanced-general}.

We next consider two illustrative balanced cases, a real shortcut and a purely imaginary shortcut. In the first case, $\delta=0$ and $a=b=1/2$. When $\theta=0$, define
\begin{equation}
 \Omega_{\rm R}=\sqrt{\varepsilon^2+4}.
\end{equation}
The four eigenvalues are
\begin{equation}
 0,\qquad -\varepsilon,\qquad
 \frac{\varepsilon-\Omega_{\rm R}}{2},\qquad
 \frac{\varepsilon+\Omega_{\rm R}}{2}.
 \label{eq:eigs-real}
\end{equation}
The source-to-target amplitude can be written in closed form as
\begin{equation}
 A_{\rm R}(t)=-\frac12+\frac{e^{-i\varepsilon t/2}}{2}\left[\cos\!\left(\frac{\Omega_{\rm R}t}{2}\right) +i\frac{\varepsilon}{\Omega_{\rm R}}\sin\!\left(\frac{\Omega_{\rm R}t}{2}\right)\right].
 \label{eq:A-real}
\end{equation}
The corresponding target probability is $P_{\rm R}(t)=|A_{\rm R}(t)|^2$. In the limit $\varepsilon\to0$, Eq.~\eqref{eq:A-real} reduces to $(\cos t-1)/2$, with $P_{\rm R}(t)$ thus recovering Eq.~\eqref{eq:balanced-reference}. For $\varepsilon\neq0$, the first maximum is
generally determined numerically.

The second case $\theta=\pi/2$ is analytically simple and provides an important counterexample to the idea that spectral symmetry by itself restores optimal transport. Equation~\eqref{eq:charpoly-delta} reduces to
\begin{equation}
 f(\lambda)=\lambda^2
 \left[\lambda^2-(1+\varepsilon^2)\right],
\end{equation}
so that
\begin{equation}
 \lambda_{1,2}=0,\qquad \lambda_{3,4}=\pm\Omega_{\rm I},\qquad \Omega_{\rm I}=\sqrt{1+\varepsilon^2}.
 \label{eq:eigs-imag}
\end{equation}
Despite the double zero eigenvalue, the exact transition amplitude is
\begin{equation}
 A_{\rm I}(t)=\frac{\cos(\Omega_{\rm I}t)-1}{2(1+\varepsilon^2)}.
 \label{eq:A-imag}
\end{equation}
In particular, $A_{\rm I}(0)=0$, as required by orthogonality of the source and target states. The probability is
\begin{equation}
 P_{\rm I}(t)=\frac{1}{(1+\varepsilon^2)^2}\sin^4\!\left(\frac{\Omega_{\rm I}t}{2}\right).
 \label{eq:P-imag}
\end{equation}
Hence the first maximum occurs at
\begin{equation}
 \tau_{\rm I}=\frac{\pi}{\sqrt{1+\varepsilon^2}},
 \qquad
 P_{\rm I}^{\max}=\frac{1}{(1+\varepsilon^2)^2}.
\end{equation}
Because the sine factor in Eq.~\eqref{eq:P-imag} is bounded by unity and attains that bound at $\tau_{\rm I}$, this is also the global maximum over all times. Thus, for every $\varepsilon\neq0$, perfect transfer is impossible for this fixed Hamiltonian, rather than merely absent at the first maximum. The arrival flux is
\begin{equation}
 \Phi_{\rm I}=\frac{1}{\pi(1+\varepsilon^2)^{3/2}}.
 \label{eq:Phi-imag}
\end{equation}
For every nonzero $\varepsilon$, $\Phi_{\rm I}<1/\pi=\Phi_{\rm ref}(0)$. Thus, at the balanced point, the purely imaginary shortcut restores the symmetry $\lambda\leftrightarrow-\lambda$ but neither perfect transfer nor the reference flux. The restoration of spectral reflection symmetry at $\theta=\pi/2$ should therefore not be interpreted as a recovery of the shortcut-free dynamics. Although the odd term in the characteristic polynomial vanishes, the imaginary component of the shortcut still couples dynamically relevant modes. A Krylov-space analysis making this distinction explicit is provided in Appendix~\ref{app:krylov}.

\begin{figure}[h]
\centering
\includegraphics[width=0.60\linewidth]{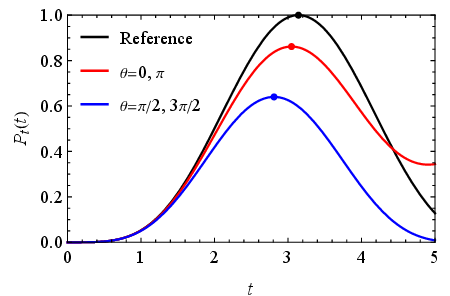}
\caption{Target probability $P_t(t)$ for the balanced diamond, $a=b=1/2$. The shortcut-free reference ($\varepsilon=0$, black) is compared with a real shortcut ($\theta=0,~\pi$, red) and a purely imaginary shortcut ($\theta=\pi/2,~3\pi/2$, blue), both with strength $\varepsilon=0.5$. The reference diamond achieves perfect transfer, whereas both shortcut configurations reduce the first probability maximum. The purely imaginary shortcut restores spectral reflection symmetry but does not recover the shortcut-free transport dynamics. Colored dots indicate the first local maxima used to determine the arrival times and the corresponding arrival fluxes}
\label{Fig3}
\end{figure}

To illustrate these two limiting cases directly in the time domain, Fig.~\ref{Fig3} compares the target probability for the shortcut-free balanced diamond with the dynamics obtained after introducing a shortcut of strength $\varepsilon=0.5$ at $\theta=0$ and $\theta=\pi/2$. The shortcut-free diamond already supports perfect transfer, whereas both shortcut configurations reduce the height of the first probability maximum. In particular, although
$\theta=\pi/2$ restores spectral reflection symmetry, its first maximum remains substantially below that of both the reference diamond and the real-shortcut case.

The balanced configuration therefore provides a useful limiting case: because the shortcut-free diamond already realizes perfect transfer, there is no room for increasing the peak transfer probability above unity, and the addition of the central edge is detrimental for the parameters considered here. This observation motivates us to move
away from the balanced point. When the two hoppings are asymmetric, $\delta\neq0$, the reference transport is no longer optimal, and the shortcut phase can then become a genuine control parameter capable of compensating for, or even reversing, the Braess-like degradation.

For the unbalanced diamond with nonzero $\delta$ and $\cos\theta=0$, the characteristic polynomial is still even,
\begin{equation}
 \lambda^4-A\lambda^2+4\delta^2=0,
 \qquad
 A=1+4\delta^2+\varepsilon^2,
 \label{eq:even-general}
\end{equation}
with eigenvalues
\begin{equation}
 \lambda=\pm
 \sqrt{\frac{A\pm\sqrt{A^2-16\delta^2}}{2}}.
 \label{eq:eigs-even-general}
\end{equation}
The double zero eigenvalue therefore occurs only at $\delta=0$ and is not a generic consequence of choosing $\theta=\pi/2$.

\section{Phase optimization and control of the Braess penalty}\label{sec:optimization}

The previous analysis shows that the shortcut phase modifies both the spectral structure and the interference between alternative propagation paths. We now turn to the central control question of whether this phase dependence can be exploited to mitigate the transport degradation produced by the added connection, and under which conditions the Braess-like penalty can be suppressed or even reversed.

For generic $(\delta,\varepsilon,\theta)$, the first-maximum condition contains four interfering spectral components and does not lead to a useful closed expression for $\tau$. We therefore evaluate the dynamics numerically after diagonalizing the $4\times4$ Hamiltonian. If $\lambda_n$ and $\ket{\phi_n}$ are its eigenpairs, the transition amplitude is computed as
\begin{equation}
 A_{s\to t}(t)=\sum_{n=1}^{4}\braket{t|\phi_n}\braket{\phi_n|s}e^{-i\lambda_nt}.
 \label{eq:spectral-amplitude}
\end{equation}
For each parameter set, a temporal scan brackets the first local maximum of $|A_{s\to t}(t)|^2$, after which a root-finding procedure applied to the temporal derivative determines $\tau$ and the corresponding probability $P_t(\tau)$. The phase optimization then maximizes Eq.~\eqref{eq:flux} over $0\leq\theta<2\pi$. Further details of the numerical first-maximum search and phase optimization procedure are given in Appendix~\ref{app:numerics}.

An exact reflection symmetry provides a useful check on this optimization. Let $R$ interchange the two intermediate vertices, $R\ket{v}=\ket{w}$ and $R\ket{w}=\ket{v}$, while leaving $\ket{s}$ and $\ket{t}$ unchanged. Then $R\,H(\delta,\varepsilon,\theta)\,R^\dagger =H(-\delta,\varepsilon,-\theta)$, and therefore
\begin{equation}
 P_t(t;\delta,\varepsilon,\theta) = P_t(t;-\delta,\varepsilon,-\theta), \qquad
 \Phi(\delta,\varepsilon,\theta) = \Phi(-\delta,\varepsilon,-\theta).
 \label{eq:reflection-symmetry}
\end{equation}
It follows in particular that
\begin{equation}
 \Phi_{\rm opt}(-\delta,\varepsilon)=\Phi_{\rm opt}(\delta,\varepsilon).
 \label{eq:Phiopt-even}
\end{equation}
For any optimal phase $\theta_{\rm opt}$ at a given imbalance $\delta$, the phase $-\theta_{\rm opt}$ is also optimal at the opposite imbalance $-\delta$, where all phases are understood modulo $2\pi$. At $\delta=0$, the target dynamics is even in $\theta$, so $\theta=\pi/2$ and $3\pi/2$ yield identical target probabilities, although the populations of the two intermediate vertices are interchanged.

A second exact symmetry constrains the phase dependence at fixed hopping imbalance. In the original vertex basis
$\{\ket{s},\ket{v},\ket{w},\ket{t}\}$, introduce the unitary operator
\begin{equation}
 Q=\operatorname{diag}(1,-1,-1,1).
\end{equation}
Direct inspection of Eq.~\eqref{eq:Hgeneral} gives
\begin{equation}
 H(\delta,\varepsilon,\pi-\theta)=-Q\,H^*(\delta,\varepsilon,\theta)\,Q,
 \label{eq:phase-conjugation}
\end{equation}
where the asterisk denotes complex conjugation in the original vertex basis. Consequently, the corresponding time-evolution operators satisfy 
\begin{equation}
 U(t;\delta,\varepsilon,\pi-\theta)=Q\,U^*(t;\delta,\varepsilon,\theta)\,Q.
\end{equation}
Since $Q\ket{s}=\ket{s}$ and $Q\ket{t}=\ket{t}$, the transition amplitudes satisfy
\begin{equation}
 A_{s\to t}(t;\delta,\varepsilon,\pi-\theta)=A_{s\to t}^*(t;\delta,\varepsilon,\theta).
\end{equation}
It follows that
\begin{equation}
 P_t(t;\delta,\varepsilon,\theta)=P_t(t;\delta,\varepsilon,\pi-\theta),
 \label{eq:phase-symmetry}
\end{equation}
which implies
\begin{align}
 \tau(\delta,\varepsilon,\theta)&=\tau(\delta,\varepsilon,\pi-\theta),\\
 \Phi(\delta,\varepsilon,\theta)&=\Phi(\delta,\varepsilon,\pi-\theta).
 \label{eq:phase-flux-symmetry}
\end{align}
In particular, the two real shortcuts, $\theta=0$ and $\theta=\pi$, generate identical target probabilities at all times. Moreover, any optimal phase distinct from $\pi/2$ and $3\pi/2$ has a symmetry-related optimal partner at $\pi-\theta_{\rm opt}$. Consequently, a unique optimal phase can only occur at $\theta=\pi/2$ or $\theta=3\pi/2$. These relations provide exact constraints on the numerical phase optimization.

The phases $\theta=\pi/2$ and $\theta=3\pi/2$ are fixed points of the transformation $\theta\mapsto\pi-\theta$ modulo $2\pi$. Equation~\eqref{eq:phase-flux-symmetry} therefore implies that both phases are stationary points of the flux whenever $\Phi(\theta)$ is differentiable there. This symmetry explains why these particular phases are natural candidates for phase locking. Their classification as local or global maxima, however, requires information about the full finite-time dynamics.

\begin{figure}[h]
\centering
\includegraphics[width=\linewidth]{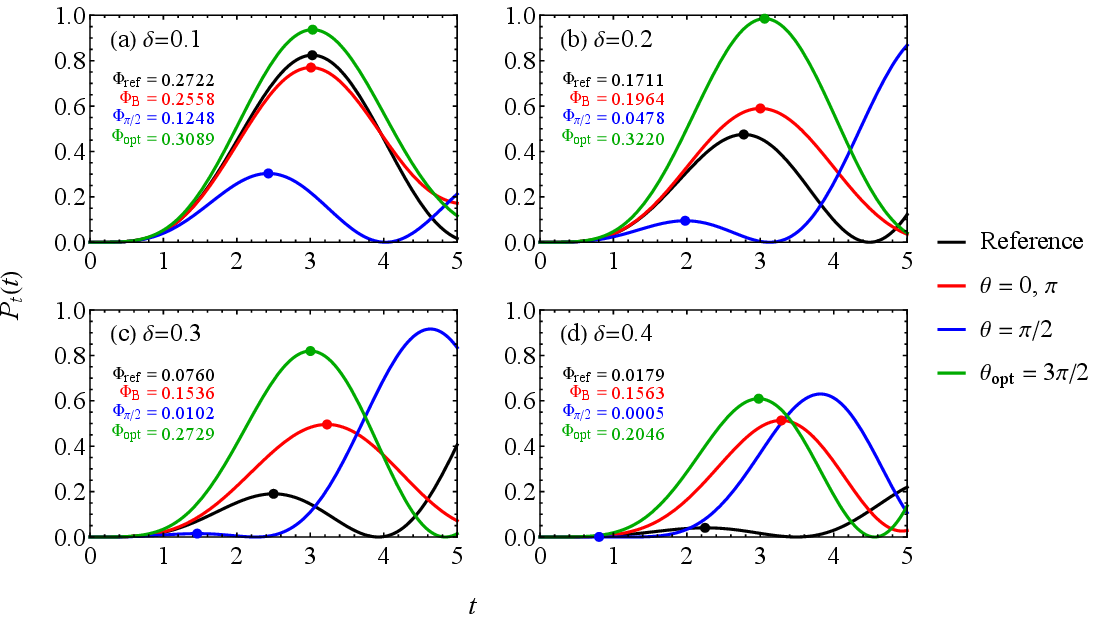}
\caption{Target probability $P_t(t)$ for the unbalanced diamond with (a) $\delta=0.1$, (b) $\delta=0.2$, (c) $\delta=0.3$, and (d) $\delta=0.4$. The shortcut-free reference ($\varepsilon=0$, black) is compared with the real shortcut ($\theta=0,~\pi$, red), the purely imaginary shortcut ($\theta=\pi/2$, blue), and the optimized phase
($\theta_{\rm opt}=3\pi/2$, green). The three shortcut configurations have $\varepsilon=0.5$. The corresponding arrival fluxes $\Phi_{\rm ref}$, $\Phi_{\rm B}$, $\Phi_{\pi/2}$, and $\Phi_{\rm opt}$ are indicated in each panel. For $\delta=0.1$, phase optimization reverses the Braess penalty induced by the real shortcut, whereas for larger imbalances it further enhances an already beneficial shortcut. For $\theta=\pi/2$, the first local maximum can become extremely small and nearly indistinguishable from the baseline on the displayed probability scale. Colored dots indicate the first local maxima used to determine the arrival times and the corresponding arrival fluxes}
\label{Fig4}
\end{figure}

The role of phase control is most clearly exposed away from the perfectly balanced point. Figure~\ref{Fig4} reveals a pronounced dependence of the first-arrival flux on both the hopping imbalance and the shortcut phase. For all four parameter sets shown, the global numerical optimization over the shortcut phase yields $\theta_{\rm opt}=3\pi/2$, although the relative performance of the shortcut-free, real-shortcut, and phase-controlled configurations changes substantially with $\delta$. For $\delta=0.1$ [Fig.~\ref{Fig4}(a)], the fluxes follow the hierarchy
\begin{equation}
\Phi_{\rm opt}>\Phi_{\rm ref}>\Phi_{\rm B}>\Phi_{\pi/2},
\end{equation}
which corresponds to the clearest Braess-like regime: the real shortcut degrades transport relative to the shortcut-free reference, whereas phase optimization not only suppresses this penalty but reverses it, allowing the graph with the additional edge to outperform the reference configuration. For $\delta=0.2$ [Fig.~\ref{Fig4}(b)], the hierarchy changes to
\begin{equation}
\Phi_{\rm opt}>\Phi_{\rm B}>\Phi_{\rm ref}>\Phi_{\pi/2}.
\end{equation}
In this case, the real shortcut itself becomes beneficial relative to the reference, while the optimized phase provides a further enhancement. The same ordering persists for $\delta=0.3$ and $0.4$ [Figs.~\ref{Fig4}(c,d)], although the contrast between the two opposite purely imaginary shortcut phases becomes increasingly pronounced. In particular, for $\theta=\pi/2$ the first local maximum becomes very small: at $\delta=0.3$ it yields only $\Phi_{\pi/2}\simeq0.0102$, while at $\delta=0.4$ the corresponding first peak is so strongly suppressed that it is essentially invisible on the scale of the plot, giving $\Phi_{\pi/2}\simeq5\times10^{-4}$. These small values indicate that the earliest coherent contribution reaching the target undergoes nearly destructive interference, so that only a very small probability is transferred at the first local maximum even though a substantially larger recurrence appears later in time. By contrast, the opposite imaginary phase, $\theta_{\rm opt}=3\pi/2$, maximizes the first-arrival flux for all four values of $\delta$ considered here. This result is also consistent with the short-time expansion in Eq.~\eqref{eq:short-time-P}: for $\delta>0$, the leading phase-sensitive correction favors the sector $\sin\theta<0$, which contains $\theta=3\pi/2$. The short-time analysis therefore provides an analytical indication of the preferred phase sector, although it does not by itself establish the global optimum, which follows from the full numerical optimization of the first-arrival flux.

Figure~\ref{Fig4} therefore illustrates an important feature of the problem: the same Braess-type topology containing the additional shortcut can support either transport degradation or transport enhancement, depending on the interplay between hopping imbalance and phase-controlled interference. In particular, the presence of the central shortcut does not by itself imply a Braess penalty: as the imbalance increases, even the real shortcut can outperform the shortcut-free reference, while phase optimization produces a further improvement. Increased connectivity is thus neither intrinsically detrimental nor intrinsically advantageous in the quantum setting; its effect is determined by how the added edge reshapes coherent propagation between source and target. 

\begin{figure}[h]
\centering
\includegraphics[width=\linewidth]{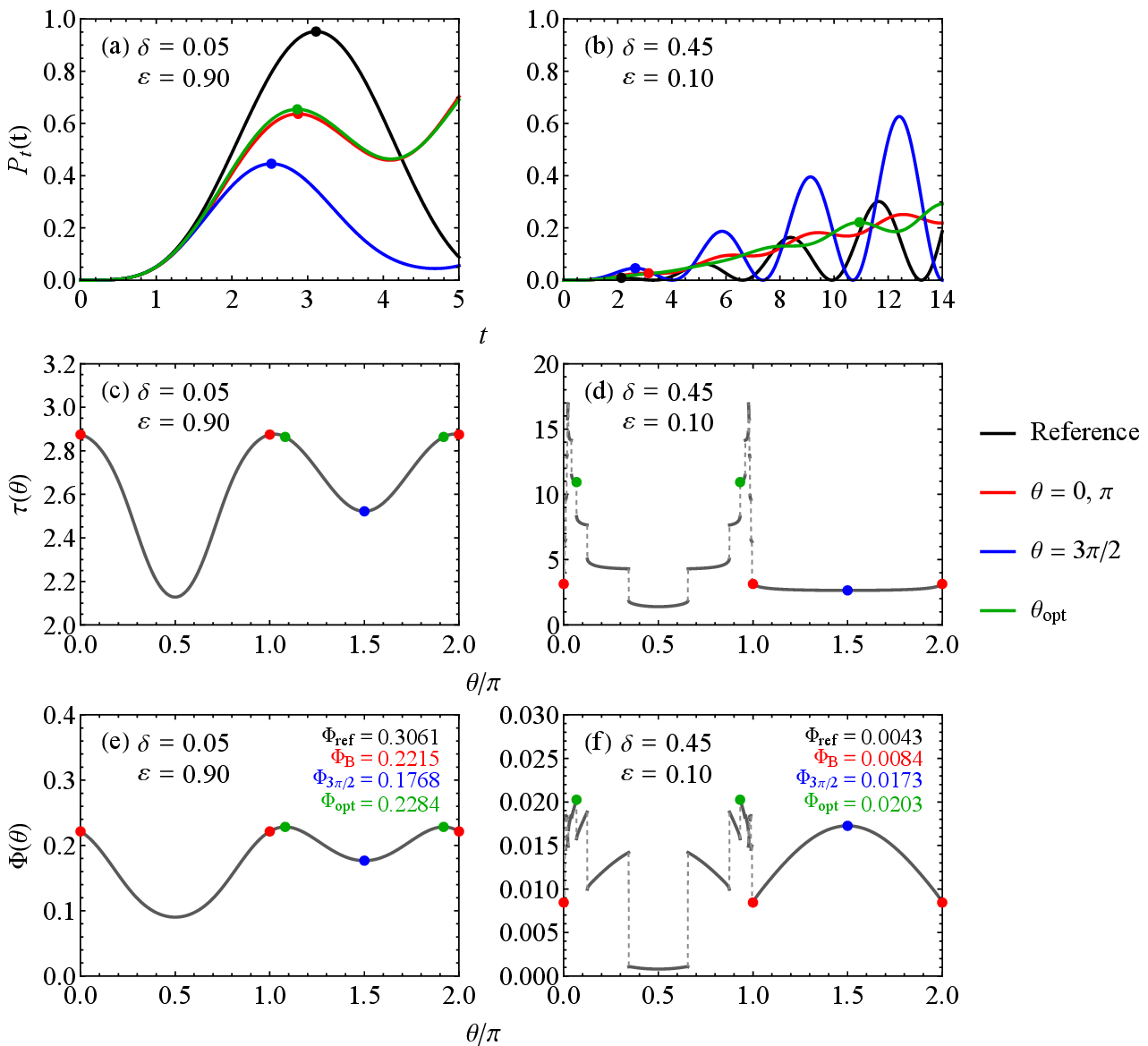}
\caption{Phase optimization for two representative parameter sets exhibiting nonlocked optimal phases ($\theta_{\rm opt}\neq3\pi/2$). Panels (a) and (b) show the target probability $P_t(t)$ for $(\delta,\varepsilon)=(0.05,0.90)$ and
$(0.45,0.10)$, respectively. The shortcut-free reference ($\varepsilon=0$, black) is compared with the real shortcut ($\theta=0,~\pi$, red), the purely imaginary shortcut ($\theta=3\pi/2$, blue), and the optimized phase ($\theta_{\rm opt}$, green). Colored dots indicate the first local maxima used to determine the arrival times and the corresponding
arrival fluxes. Panels (c) and (d) show the arrival time $\tau(\theta)$, whereas panels (e) and (f) show the corresponding arrival flux $\Phi(\theta)$. Colored dots in these panels identify the corresponding shortcut phases.
The optimized phases are $\theta_{\rm opt}/\pi\simeq1.0814$ and $0.06785$, with symmetry-related partners at $1.9186$ and $0.93215$, respectively. The arrival fluxes $\Phi_{\rm ref}$, $\Phi_{\rm B}$, $\Phi_{3\pi/2}$, and $\Phi_{\rm opt}$ are indicated in panels (e) and (f). Dashed segments connect discontinuous branches associated with changes in the first local maximum and serve only as guides to the eye}
\label{Fig5}
\end{figure}

There is no a priori reason to expect a single phase to maximize the arrival flux throughout the entire parameter space. In general, $\theta_{\rm opt}$ may depend on both the hopping imbalance $\delta$ and the shortcut strength $\varepsilon$, since the shortcut phase modifies the spectrum and the interference between the available transport channels. Figure~\ref{Fig5} examines two representative parameter sets for which optimization of the shortcut phase produces a genuine nonlocked optimum, i.e., the phase maximizing the first-arrival flux does not coincide with the special value $\theta=3\pi/2$. The two examples were deliberately chosen from different regions of parameter space. The case $(\delta,\varepsilon)=(0.05,0.90)$ corresponds to a weakly imbalanced diamond with a strong shortcut, whereas $(\delta,\varepsilon)=(0.45,0.10)$ represents a strongly imbalanced diamond with a comparatively weak shortcut.

Panels (a) and (b) of Fig.~\ref{Fig5} show the time evolution of the target probability $P_t(t)$ for four configurations in each of the two representative parameter sets. The black curve represents the shortcut-free reference, the red curve corresponds to the real shortcut ($\theta=0,\pi$), the blue curve to the phase-locked value $\theta=3\pi/2$, and the green curve to the numerically optimized phase. The colored dots mark the first local maximum of each curve, rather than its global maximum over the plotted time interval. Recalling that $\tau(\theta)$ denotes the time of this first local maximum [Fig.~\ref{Fig5}(c,d)], we obtain the corresponding arrival flux
$\Phi(\theta)=P_t[\tau(\theta)]/\tau(\theta)$ [Fig.~\ref{Fig5}(e,f)]. Consequently, later and possibly much larger
oscillation peaks do not redefine the transport event. This distinction is especially visible in Fig.~\ref{Fig5}(b), where the black and blue curves reach substantially larger probabilities at later times than at their marked first maxima, but those later peaks are intentionally excluded by the first-arrival prescription.

For $(\delta,\varepsilon)=(0.05,0.90)$, the shortcut-free diamond already exhibits efficient transport, with $\Phi_{\rm ref}\simeq0.3061$. Introducing a real shortcut reduces the arrival flux to $\Phi_{\rm B}\simeq0.2215$, corresponding to a Braess penalty of approximately $27.6\%$. The special phase $\theta=3\pi/2$ further reduces the flux to approximately $0.1768$. Phase optimization instead yields $\Phi_{\rm opt}\simeq0.2284$ at $\theta_{\rm opt}/\pi\simeq1.0814$, with a symmetry-related optimal phase at $\theta/\pi\simeq1.9186$. Although the optimized flux exceeds the real-shortcut value by only approximately $3.1\%$, it represents an improvement of approximately $29.2\%$ over the value at $\theta=3\pi/2$.

As illustrated in panels (c) and (e) of Fig.~\ref{Fig5}, both $\tau(\theta)$ and $\Phi(\theta)$ vary smoothly throughout most of the phase interval for this parameter set. The improvement over the real shortcut arises
primarily from a larger first-maximum probability, which increases by approximately $2.7\%$, while the arrival time decreases by about $0.4\%$. Thus, in this regime, phase optimization enhances the transfer probability without delaying transport. Nevertheless, the optimized flux remains approximately $25.4\%$ below the reference value. According to the classification in Table~\ref{tab:transport-regimes}, this example therefore represents partial suppression of the Braess penalty rather than its complete suppression or reversal.

The situation is qualitatively different for $(\delta,\varepsilon)=(0.45,0.10)$. The strongly imbalanced shortcut-free diamond exhibits a very small arrival flux, $\Phi_{\rm ref}\simeq0.0043$. In this regime, even the real shortcut improves transport, yielding $\Phi_{\rm B}\simeq0.0084$, whereas the special phase $\theta=3\pi/2$ further increases the flux to approximately $0.0173$. Nevertheless, numerical phase optimization identifies a larger flux, $\Phi_{\rm opt}\simeq0.0203$, at $\theta_{\rm opt}/\pi\simeq0.06785$, with a symmetry-related optimal phase at $\theta/\pi\simeq0.93215$. The optimized flux is approximately $17.4\%$ larger than that obtained at $\theta=3\pi/2$
and exceeds the real-shortcut and shortcut-free values by factors of approximately $2.40$ and $4.73$, respectively.

Unlike the previous example, the improvement is associated with a substantial increase in the arrival time, as illustrated in panel (b) of Fig.~\ref{Fig5}. The optimized phase produces its first local maximum at $\tau_{\rm opt}\simeq10.9386$, with a corresponding probability of approximately $0.2216$. Relative to the special phase
$\theta=3\pi/2$, the arrival time and the first-maximum probability increase by factors of approximately $4.13$ and $4.85$, respectively. The increase in probability therefore more than compensates for the longer arrival time. This example illustrates that optimizing the arrival flux does not necessarily favor the earliest arrival or the largest transfer probability alone. As a figure of merit, the arrival flux $\Phi$ accounts for the competition between these two quantities.

Panels (d) and (f) of Fig.~\ref{Fig5} also reveal an important feature of the first-maximum definition. Unlike the smooth behavior found for the first parameter set, $\tau(\theta)$ is strongly piecewise in the second case. As the shortcut phase varies continuously, the identity of the earliest local maximum of $P_t(t)$ can change from one temporal peak to another. At such a switching point, the underlying unitary evolution remains continuous in $\theta$, but the derived quantity $\tau(\theta)$, defined by selecting the first local maximum, can jump discontinuously. Because $\Phi(\theta)=P_t[\tau(\theta)]/\tau(\theta)$, these branch switches are inherited by the flux profile. The dashed segments in panels (d) and (f) therefore do not represent a physical interpolation between the two values. They merely indicate where the first-maximum selector changes branch.

A closer inspection of the second nonlocked example reveals that the optimized phase lies in the immediate vicinity of a bifurcation of the temporal extrema. At the critical point $(t_c,\theta_c)$, the conditions
\begin{equation}
\left.
\frac{\partial P_t}{\partial t}
\right|_{(t_c,\theta_c)}=0,
\qquad
\left.
\frac{\partial^2 P_t}{\partial t^2}
\right|_{(t_c,\theta_c)}=0
\label{eq:temporal-fold}
\end{equation}
are simultaneously satisfied. For $(\delta,\varepsilon)=(0.45,0.10)$, these conditions yield $t_c\simeq8.35563$ and
$\theta_c/\pi\simeq0.0678532$. The third temporal derivative is nonzero at this point, identifying a stationary inflection point rather than a local maximum. Consequently, at $\theta=\theta_c$, the arrival time is determined by the later maximum, yielding $\tau(\theta_c)\simeq10.9386$. As the phase crosses the critical value, a maximum--minimum pair emerges near $t_c$. The newly formed maximum becomes the first local maximum, causing a discontinuous jump in the arrival time even though the underlying unitary dynamics remains smooth. Thus, the nonlocked optimum in this regime is associated with a change in the structure of the temporal extrema rather than with a conventional smooth maximum of the phase-dependent flux.

The green markers in the phase-dependent panels also emphasize that the optimization produces pairs of equivalent solutions. For $(\delta,\varepsilon)=(0.05,0.90)$, the optimal phases $\theta/\pi\simeq1.0814$ and $1.9186$ yield
identical values of $\tau$, $P_t(\tau)$, and $\Phi$ to the displayed numerical precision. Likewise, for $(\delta,\varepsilon)=(0.45,0.10)$, the optimal phases $\theta/\pi\simeq0.0678531$ and $0.932147$ yield the same transport quantities. Only one representative optimized trajectory is therefore required in panels (a) and (b), whereas both optimal phases are displayed in panels (c)--(f). Their occurrence provides a useful numerical check
of the phase symmetries of the model.

Taken together, the two examples demonstrate that the optimal phase is not universally locked to $3\pi/2$. In the first case, the optimal phases are slightly displaced from the real-shortcut phases, leading to a modest recovery of the arrival flux. In the second case, the optimal phases lie close to, but do not coincide with, the real-shortcut phases and are associated with a different first-maximum branch and a much later transfer event. Thus, the nonlocking phenomenon reflects the full phase-dependent spectral and interference structure of the quantum walk rather than a perturbative correction to a universally preferred phase. This observation also motivates performing
continuous phase optimization rather than restricting the search to the discrete values $0$, $\pi$, and $3\pi/2$.

Because the first-maximum selection rule can induce discontinuities in $\Phi(\theta)$, the supremum in Eq.~\eqref{eq:threefluxes} is not necessarily attained. Our numerical procedure therefore estimates the global optimal flux by retaining the largest flux among the evaluated and locally refined phase candidates, as detailed in Appendix~\ref{app:numerics}. Particular numerical care is required near transitions between competing temporal extrema.

\begin{figure}[h]
\centering
\includegraphics[width=\linewidth]{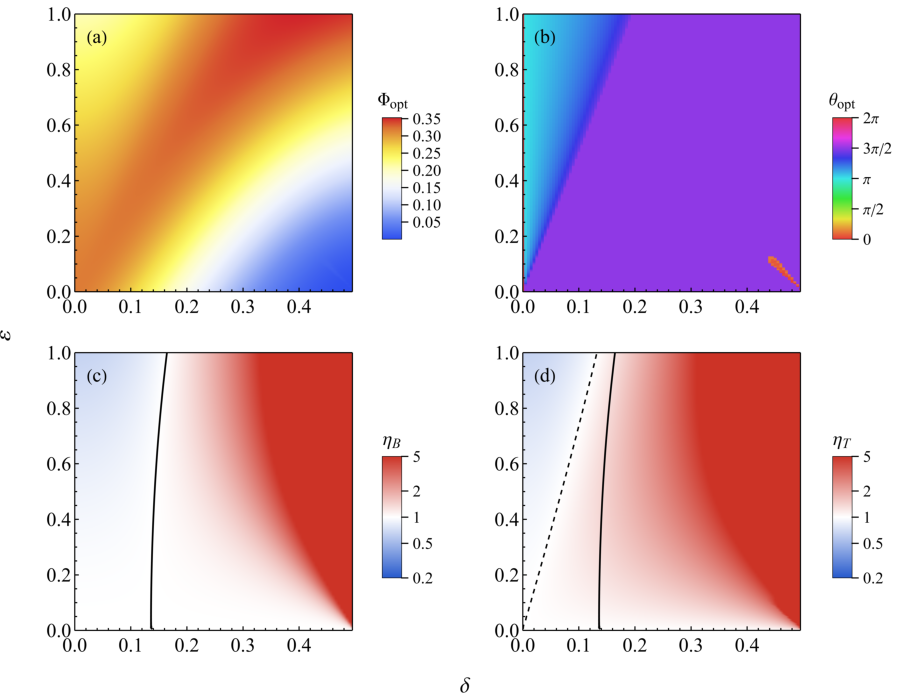}
\caption{Global transport landscape as a function of the hopping imbalance $\delta$ and the shortcut strength $\varepsilon$. Panel (a) shows the optimized arrival flux $\Phi_{\rm opt}$, whereas panel (b) shows the corresponding optimal phase $\theta_{\rm opt}$. A broad region of the parameter space exhibits phase locking at $\theta_{\rm opt}=3\pi/2$. For $\varepsilon=0$, the shortcut phase is physically irrelevant and $\theta_{\rm opt}$ is therefore undefined. Panel (c) shows the Braess ratio $\eta_{\rm B}=\Phi_{\rm B}/\Phi_{\rm ref}$, with the solid black contour indicating $\eta_{\rm B}=1$ and separating detrimental ($\eta_{\rm B}<1$) from beneficial ($\eta_{\rm B}>1$) real shortcuts. Panel (d) shows the total optimized ratio $\eta_{\rm T}=\Phi_{\rm opt}/\Phi_{\rm ref}$. The solid and dashed black contours indicate $\eta_{\rm B}=1$ and $\eta_{\rm T}=1$, respectively. The region satisfying $\eta_{\rm B}<1<\eta_{\rm T}$ corresponds to phase-induced reversal of the Braess penalty. The color scales in panels (c) and (d) are logarithmic and saturate outside the interval $0.2\leq\eta\leq5$. The calculations are performed on a $100\times201$ parameter grid covering $0\leq\delta\leq0.495$ and $0\leq\varepsilon\leq1$, with increments of $0.005$ in both parameters}
\label{Fig6}
\end{figure}

A global characterization therefore requires examining both the optimized arrival flux $\Phi_{\rm opt}(\delta,\varepsilon)$ and the corresponding optimal phase $\theta_{\rm opt}(\delta,\varepsilon)$ over the full parameter plane. However, owing to the reflection symmetry in Eq.~\eqref{eq:reflection-symmetry} and the evenness of the optimized flux established in Eq.~\eqref{eq:Phiopt-even}, it is sufficient to display the $\delta\geq0$ sector, as shown in Fig.~\ref{Fig6}. The upper limit $\delta=0.495$ is chosen to remain below the singular limit $\delta=1/2$, at which $b=1/2-\delta$ vanishes and the shortcut-free graph no longer supports transport between the source and target vertices.

Panel (a) of Fig.~\ref{Fig6} shows the numerically optimized arrival flux $\Phi_{\rm opt}(\delta,\varepsilon)$. The predominantly smooth variation of $\Phi_{\rm opt}$ across the parameter plane shows that, for sufficiently strong shortcuts, phase optimization can sustain substantial transport even as the outer hopping amplitudes become increasingly unbalanced. In particular, the optimized shortcut compensates for the strong suppression of shortcut-free transport that occurs as $\delta$ approaches $1/2$. By contrast, in the reference graph, the increasingly weak hopping amplitude $b=1/2-\delta$ progressively inhibits transfer between the source and target.

Panel (b) of Fig.~\ref{Fig6} shows the corresponding optimal phase $\theta_{\rm opt}$. The most striking feature is the broad region of parameter space in which the optimal phase is locked at $\theta_{\rm opt}=3\pi/2$. Using a relative flux-gap tolerance of $10^{-8}$, approximately $79.28\%$ of the $20\,000$ sampled parameter pairs with $\varepsilon>0$ are classified as locked to $\theta=3\pi/2$. This fraction varies only slightly, from $79.275\%$ to $79.745\%$, when the tolerance is increased from $10^{-10}$ to $10^{-4}$, indicating that the extent of the locking region is robust against variations in the numerical classification threshold. The locking classification at $\zeta=10^{-8}$ is also preserved at every sampled parameter pair when the stored phase candidates are reevaluated using the enhanced first-maximum detection procedure described in Appendix~\ref{app:convergence}. Along the upper boundary $\varepsilon=1$, the sampled phase map displays nonlocked optimal phases at $\delta=0.190$, whereas locking to $\theta=3\pi/2$ is recovered at $\delta=0.195$, locating the transition between these two consecutive grid points.

The symmetry established in Eq.~\eqref{eq:phase-flux-symmetry} provides a natural interpretation of this transition:
the two symmetry-related nonlocked optima approach the fixed phase $\theta=3\pi/2$. More generally, the locking threshold shifts with the shortcut strength, showing that $3\pi/2$ is not a universal optimum throughout the full
parameter space. Nevertheless, its dominance over such an extended region is consistent with the short-time expansion
in Eq.~\eqref{eq:short-time-P}, whose leading phase-sensitive correction favors the sector $\sin\theta<0$ for $\delta>0$. Although this expansion identifies a preferred phase sector at short times, the extended locking at $3\pi/2$ emerges from the full numerical optimization of the arrival flux.

A small nonlocking region is also visible in panel (b) of Fig.~\ref{Fig6} for large hopping imbalances and weak shortcuts. As $\delta$ approaches $1/2$, one of the outer hopping amplitudes becomes very small, and the optimal phase can change abruptly between values near $0$, $\pi$, and $3\pi/2$. As illustrated by the second example in Fig.~\ref{Fig5}, such abrupt changes can be associated with changes in the structure of the temporal extrema. The switching between competing branches of the first local maximum produces discontinuities in both $\tau(\theta)$ and $\Phi(\theta)$, which can influence the selection of the optimal phase. This mechanism highlights the role of the temporal structure of coherent transport in shaping the phase-optimization landscape.

Panel (c) of Fig.~\ref{Fig6} characterizes the Braess penalty through the ratio $\eta_{\rm B}=\Phi_{\rm B}/\Phi_{\rm ref}$. The solid black contour marks $\eta_{\rm B}=1$. To the left of this contour, $\eta_{\rm B}<1$, so that introducing a real shortcut ($\theta=0,\pi$) reduces the arrival flux and produces the quantum analogue of the Braess
penalty. For larger hopping imbalances, the contour is crossed and $\eta_{\rm B}>1$, so that the same real shortcut becomes beneficial. The nearly vertical contour over the explored parameter range indicates that the boundary of the Braess region is determined primarily by the hopping imbalance, with a weaker dependence on the shortcut strength.

Panel (d) of Fig.~\ref{Fig6} contains the central result of the global analysis. It displays the ratio $\eta_{\rm T}=\Phi_{\rm opt}/\Phi_{\rm ref}$, together with both relevant boundaries. The solid contour again denotes $\eta_{\rm B}=1$, whereas the dashed contour denotes $\eta_{\rm T}=1$. For $\varepsilon>0$, these two curves divide the parameter plane into three physically distinct regions. To the left of the dashed contour, $\eta_{\rm T}<1$, so that even the phase-optimized shortcut does not outperform the shortcut-free reference. Between the dashed and solid contours, $\eta_{\rm B}<1<\eta_{\rm T}$, and the system displays a genuine phase-induced reversal of the Braess penalty: the real shortcut is detrimental, but an appropriate complex phase not only suppresses the degradation but also raises the arrival flux above the reference value. Finally, to the right of the solid contour, $\eta_{\rm B}>1$, so that the real shortcut is already advantageous and phase optimization can provide an additional enhancement rather than a reversal of the Braess penalty. The dashed contour $\eta_{\rm T}=1$ exhibits a considerably stronger dependence on $\varepsilon$ than the solid contour $\eta_{\rm B}=1$. As $\varepsilon\to0^+$, the dashed contour approaches $\delta=0$, whereas the solid contour approaches $\delta\simeq0.136$. At $\varepsilon=1$, these contours are then located at $\delta\simeq0.132$ and $\delta\simeq0.164$, respectively.

The large enhancement ratios observed near $\delta=1/2$ reflect the strong suppression of the shortcut-free arrival flux as one of the outer hopping amplitudes approaches zero. Consequently, $\eta_{\rm B}$ and $\eta_{\rm T}$ can become very large without a correspondingly large absolute arrival flux. The optimized arrival flux shown in panel (a) of Fig.~\ref{Fig6} therefore provides complementary information to the relative enhancement maps in panels (c) and (d).

This global classification is also consistent with the dynamical examples presented in Fig.~\ref{Fig4}. For $\varepsilon=0.5$ and $\delta=0.1$, the system lies within the reversal region, so that $\Phi_{\rm opt}>\Phi_{\rm ref}>\Phi_{\rm B}$. By contrast, for the larger imbalances $\delta=0.2$, $0.3$, and $0.4$, the system lies beyond the
$\eta_{\rm B}=1$ contour and satisfies $\Phi_{\rm opt}>\Phi_{\rm B}>\Phi_{\rm ref}$. Thus, the global maps reveal two distinct roles of phase control: in the presence of a Braess penalty, it can reverse the detrimental effect
of the shortcut, whereas in its absence it can further enhance an already beneficial shortcut. Taken together, these results show that the effect of a quantum shortcut cannot be characterized by its hopping strength alone. Its complex phase provides an independent control parameter capable of qualitatively changing the transport regime.

\section{Relation to the classical Braess paradox}\label{sec:classical}

The present quantum effect is structurally analogous to, but dynamically distinct from, the classical Braess paradox. In the classical problem, agents choose routes according to latency functions that depend on traffic flow, and the paradox is defined relative to a Wardrop equilibrium~\cite{Wardrop1952,Braess1968,Braess2005}. The degradation mechanism arises from the interplay between congestion and individual route choices: the additional link changes the equilibrium distribution of users and increases the total travel cost at equilibrium.

In the CTQW considered here, there are no strategic agents, congestion functions, or selfish route choices. A single coherent excitation propagates along alternative paths in superposition, and the shortcut modifies their interference.
The transport metric is consequently not a classical social cost but the arrival flux defined in Eq.~\eqref{eq:flux}. The quantum analogue of the Braess penalty is identified operationally by a reduction in transport performance upon adding the central edge with a real hopping amplitude, $\Phi_{\rm B}<\Phi_{\rm ref}$. The analogy therefore concerns the effect of increased connectivity on transport performance, whereas the physical mechanisms underlying
the degradation are fundamentally different. Table~\ref{tab:comparison} summarizes the structural similarities and dynamical differences between the two systems.

\begin{table}[h]
\caption{Conceptual comparison between the classical Braess paradox and the CTQW realization considered
here. The comparison is structural rather than a direct quantization of the Wardrop dynamics}
\label{tab:comparison}
\centering
\begin{tabular}{lll}
\toprule
 & Classical routing & CTQW on a diamond graph\\
\midrule
Transported entities & many agents & one coherent excitation\\
Dynamics & selfish route selection & unitary evolution\\
Performance & equilibrium travel cost & arrival flux $\Phi$\\
Extra edge & redistributes equilibrium flows & modifies quantum interference\\
Braess criterion & equilibrium cost increases & $\Phi_{\rm B}<\Phi_{\rm ref}$\\
Control & tolls/graph design & shortcut phase $\theta$\\
\bottomrule
\end{tabular}
\end{table}

This distinction also separates the present work from quantum routing games, where the classical strategic-routing structure itself is quantized~\cite{Solmeyer2018}, and from entanglement-network realizations in which the network figure of merit is concurrence after entanglement swapping~\cite{Banerjee2021}. Here, the elementary diamond is instead used as a coherent transport interferometer in which the shortcut phase provides a means of controlling
transport without changing the graph topology or the hopping strength.

\section{Discussion}\label{sec:discussion}

The exact results highlight two physically distinct roles of the complex shortcut. The quantity $\varepsilon\cos\theta$ contributes diagonal terms in the symmetric--antisymmetric representation, whereas $\varepsilon\sin\theta$ couples the two sectors. Focusing exclusively on the former contribution can therefore be misleading. Although $\cos\theta=0$ removes the odd term in the characteristic polynomial and restores spectral reflection symmetry, the magnitude of the coupling between the two sectors is then maximal.

The Krylov-space analysis presented in Appendix~\ref{app:krylov} provides a complementary interpretation of this mechanism. At the balanced point with a purely imaginary shortcut, the source-rooted Krylov subspace remains three-dimensional, but the shortcut modifies the second effective Lanczos coupling and the geometrical structure of the accessible subspace. Consequently, for $\varepsilon>0$, the physical target has a nonzero projection onto an inaccessible zero-energy state. The latter remains unpopulated throughout the evolution initiated at the source, preventing perfect source--target transfer. Spectral reflection symmetry therefore does not imply restoration of the shortcut-free dynamics. For $\varepsilon>0$ and a generic phase satisfying $\sin\theta\cos\theta\neq0$, the source-rooted Krylov subspace of the balanced diamond instead becomes four-dimensional.

The shortcut phase may also be viewed as a discrete analogue of a Peierls or Aharonov--Bohm phase. Since the outer hoppings are chosen real, the gauge-invariant phases accumulated around the two triangular loops are determined by $\theta$. In this sense, varying the shortcut phase is equivalent to controlling the effective synthetic flux associated with the loops of the diamond graph. This gauge-invariant interpretation provides a natural connection with the physics of chiral quantum walks on loop-containing graphs~\cite{Zimboras2013,Annoni2024,Luppi2026}.

Equation~\eqref{eq:TrH3} relates the third spectral moment to the closed triangular walks, whose combined contribution is proportional to $\cos\theta$. By contrast, the leading phase-sensitive correction to the source--target probability in Eq.~\eqref{eq:short-time-P} is proportional to $-\delta\sin\theta$. Closed-loop spectral properties and open source--target dynamics thus probe complementary combinations of the same gauge phase. This distinction illustrates why transport performance cannot be inferred solely from spectral reflection symmetry or from the presence of spectral degeneracies. Both the eigenvalues and the source--target overlaps of the corresponding eigenstates contribute to the transfer dynamics.

From a transport-control perspective, the present mechanism complements strategies based on engineering the hopping strengths of quantum networks. Rather than removing the shortcut or changing its magnitude, we retain the additional edge and optimize its phase. The results in Figs.~\ref{Fig4} and~\ref{Fig6} demonstrate that this procedure can reverse a Braess penalty or further enhance the transport performance of a shortcut that is already beneficial. The phase therefore acts as a control parameter through which the interference between alternative transport pathways can be modified without changing the connectivity of the network.

A central feature of the phase-optimization problem is the emergence of an extended locking region at $\theta=3\pi/2$. For the parameter grid investigated here, approximately $79\%$ of the sampled configurations with $\varepsilon>0$ are classified as locked to this phase within the numerical tolerance adopted in Appendix~\ref{app:numerics}. The exact phase symmetry established in Eq.~\eqref{eq:phase-flux-symmetry} identifies $\pi/2$ and $3\pi/2$ as distinguished phases, while the short-time expansion explains why positive hopping imbalance favors negative values of $\sin\theta$ at sufficiently short times. Neither argument, however, guarantees that $\theta=3\pi/2$ maximizes the finite-time arrival flux throughout parameter space. The observed locking region is therefore a property of the full transport dynamics rather than a direct consequence of spectral symmetry or short-time behavior alone.

The nonlocked examples in Fig.~\ref{Fig5} illustrate two qualitatively different routes to phase optimization. In the weakly imbalanced diamond with a strong shortcut, the improvement arises primarily from an increase in the first-maximum probability, accompanied by a small reduction in the arrival time. In the strongly imbalanced diamond with a weak shortcut, the optimized phase instead selects a substantially later temporal maximum, whose increased probability more than compensates for the longer arrival time. These examples highlight the competition between transfer probability and arrival time inherent in the chosen transport figure of merit.

The second example also reveals that the first-maximum selection rule can generate discontinuities in the arrival time and the corresponding arrival flux despite the smooth underlying unitary dynamics. The resulting nonsmooth optimization landscape reflects the structure of the competing temporal extrema and requires particular numerical care, as discussed in Appendix~\ref{app:numerics}.

The global maps in Fig.~\ref{Fig6}, together with the classification in Table~\ref{tab:transport-regimes}, provide a unified description of the different transport regimes, distinguishing the persistence, partial suppression, complete suppression, and reversal of an initial Braess penalty from the enhancement of an already beneficial shortcut. The complementary analysis of absolute and relative arrival fluxes reveals both the effectiveness and the limitations of phase control across the parameter space.

The target probability also has a direct information-theoretic interpretation when the walk is implemented in a quantum network that conserves excitation number and preserves the vacuum state. For a qubit encoded in the vacuum and
single-excitation sectors, the average state-transfer fidelity, after compensation of the known transfer phase, is given by~\cite{Bose2003}
\begin{equation}
 \overline{F}(t) =\frac{1}{2}+\frac{\sqrt{P_t(t)}}{3}+\frac{P_t(t)}{6}.
 \label{eq:average-transfer-fidelity}
\end{equation}
The arrival flux considered in this work therefore combines a quantity directly related to the state-transfer fidelity with the characteristic time required to reach the first transfer peak. Nevertheless, maximizing the arrival flux is not equivalent to maximizing the state-transfer fidelity alone.

Finally, the arrival flux adopted here should be understood as an operational measure of coherent transport performance. It combines transfer probability and arrival time without introducing an explicit measurement protocol or a minimum probability threshold. Alternative objectives, such as maximizing the transfer fidelity within a prescribed time window, minimizing a threshold-based arrival time, or optimizing transport in the presence of decoherence, may lead to different optimal phases. Investigating the persistence of the identified transport regimes under such alternative criteria constitutes a natural direction for future work.

\section{Conclusions} \label{sec:conclusions}

We have investigated a quantum analogue of the Braess paradox in a continuous-time quantum walk on a four-vertex diamond graph with a phase-controlled shortcut. The shortcut-free diamond admits an exact two-sector decomposition, providing a natural reference for the evaluation of transport performance. The characteristic polynomial and the analytical solutions for the balanced diamond demonstrate that restoring spectral reflection symmetry does not necessarily restore perfect transfer or the shortcut-free arrival flux.

The Krylov-space construction provides a physical interpretation of this distinction in terms of the dynamically accessible subspace. In particular, a purely imaginary shortcut in the balanced diamond modifies the effective Lanczos coupling and introduces a nonzero projection of the physical target onto an inaccessible zero-energy state, without enlarging the source-rooted Krylov subspace. The low-order Hamiltonian moments further reveal that closed-loop spectral properties and open source--target dynamics probe complementary contributions of the shortcut phase. The exact symmetries of the model constrain the phase-optimization landscape and explain the occurrence of symmetry-related optimal phases.

Using the first-maximum arrival flux as the transport figure of merit, we have identified an extended phase-locking region at $\theta=3\pi/2$, encompassing approximately $79\%$ of the sampled parameter configurations with nonvanishing shortcut strength. This locking, however, is not universal. Representative nonlocked cases reveal qualitatively distinct optimization mechanisms, including an enhancement of the first-maximum probability with a nearly unchanged arrival time and the selection of a substantially later temporal maximum whose increased probability compensates for its longer arrival time.

An important consequence of the first-maximum selection rule is that the arrival time and the corresponding arrival flux can depend discontinuously on the shortcut phase, despite the smooth dependence of the underlying unitary dynamics. This property reveals a nontrivial optimization landscape in which competing temporal extrema play an essential role and require particular numerical care.

The global transport maps, together with the dimensionless ratios $\eta_{\rm B}$, $\eta_\theta$, and $\eta_{\rm T}$, provide a systematic classification of transport regimes, ranging from the persistence to the reversal of an initial Braess penalty and including configurations in which the real shortcut is neutral or beneficial. In particular, the existence of an extended region of phase-induced reversal demonstrates that connectivity-induced transport degradation
can be overcome through coherent phase engineering without removing the additional edge or modifying its hopping strength.

The present four-vertex model thus provides an elementary framework for understanding how connectivity, interference, and phase control jointly determine coherent transport performance in quantum networks. Extensions to networks of coupled Braess motifs, alternative transport objectives, and the robustness of phase-controlled transport in the presence of decoherence constitute natural directions for future investigations.

\appendix

\section{Characteristic polynomial}\label{app:charpoly}

For completeness, the Hamiltonian in Eq.~\eqref{eq:Hgeneral} can be transformed with Eq.~\eqref{eq:SMbasis} into Eq.~\eqref{eq:HSM}. Taking the determinant of $\lambda I-H$ gives
\begin{equation}
 f(\lambda)= \lambda^4-(\Sigma^2+\Delta^2+\varepsilon^2)\lambda^2-(\Sigma^2-\Delta^2)\varepsilon\cos\theta\,\lambda+(\Sigma\Delta)^2.
\end{equation}
Since
\begin{equation}
 \Sigma^2+\Delta^2=2(a^2+b^2),\qquad
 \Sigma^2-\Delta^2=4ab,
\end{equation}
this is equivalently
\begin{equation}
 f(\lambda)=\lambda^4-\left[2(a^2+b^2)+\varepsilon^2\right]\lambda^2-4ab\varepsilon\cos\theta\,\lambda+(a^2-b^2)^2.
 \label{eq:charpoly-ab}
\end{equation}
For $a=1/2+\delta$ and $b=1/2-\delta$, Eq.~\eqref{eq:charpoly-ab} reduces directly to Eq.~\eqref{eq:charpoly-delta}. The constant term $4\delta^2$ is essential: for $\delta\neq0$, zero is not an eigenvalue.

\subsection{Source--target resolvent and spectral weights}

The characteristic polynomial determines the spectrum, but transport also depends on how the corresponding eigenspaces overlap with the source and target. This distinction is exposed directly by the resolvent
\begin{equation}
 G(z)=(zI-H)^{-1},
 \qquad z\notin\operatorname{spec}(H).
\end{equation}
A cofactor evaluation, or equivalently a Schur-complement elimination of the two intermediate vertices, gives the exact source--target element
\begin{equation}
 G_{ts}(z)=\bra{t}G(z)\ket{s}=\frac{2abz+\varepsilon\left(a^2e^{-i\theta}+b^2e^{i\theta}\right)}{D(z)},
 \label{eq:Gts-resolvent}
\end{equation}
where
\begin{equation}
 D(z)=\det(zI-H)=z^4-\left[2(a^2+b^2)+\varepsilon^2\right]z^2-4ab\varepsilon\cos\theta\,z+(a^2-b^2)^2.
\end{equation}
Thus $D(z)$ fixes the spectral poles, whereas the numerator and the associated residues determine the source--target weight carried by each eigenspace. More explicitly, the spectral resolution may be written as
\begin{equation}
 G_{ts}(z)=\sum_E\frac{\bra{t}\Pi_E\ket{s}}{z-E},
 \label{eq:Gts-projectors}
\end{equation}
where $\Pi_E$ is the projector onto the full eigenspace at energy $E$. Equation~\eqref{eq:Gts-projectors} is also valid at degeneracies and makes clear why spectral symmetry alone does not determine transport.

For the balanced purely imaginary shortcut, $a=b=1/2$ and $\theta=\pi/2$, Eq.~\eqref{eq:Gts-resolvent} reduces to
\begin{equation}
 G_{ts}^{(I)}(z)=\frac{1}{2z\left[z^2-(1+\varepsilon^2)\right]}.
 \label{eq:Gts-imag}
\end{equation}
Although the characteristic polynomial contains a double root at zero energy, the resolvent of a Hermitian Hamiltonian contains only simple poles associated with the corresponding spectral projectors. In the present case, one zero-energy eigenstate is orthogonal to the source-rooted dynamical subspace and therefore does not contribute to the source--target propagator. The Krylov-space construction in Appendix~\ref{app:krylov} makes this structure explicit.

\section{Balanced special cases before normalization}\label{app:balanced-general}

It is sometimes useful to retain a generic balanced outer hopping $g$, i.e., $a=b=g$, rather than setting $g=1/2$. For a real shortcut ($\theta=0$), define
\begin{equation}
 \Omega_{\rm R}^{(g)}=\sqrt{\varepsilon^2+16g^2}.
\end{equation}
Then
\begin{equation}
 A_{\rm R}^{(g)}(t)=-\frac12+\frac{e^{-i\varepsilon t/2}}{2}\left[\cos\!\left(\frac{\Omega_{\rm R}^{(g)}t}{2}\right) +i\frac{\varepsilon}{\Omega_{\rm R}^{(g)}}\sin\!\left(\frac{\Omega_{\rm R}^{(g)}t}{2}\right)\right].
\end{equation}
For a purely imaginary shortcut ($\theta=\pi/2$), define
\begin{equation}
 \Omega_{\rm I}^{(g)}=\sqrt{\varepsilon^2+4g^2}.
\end{equation}
The exact amplitude and probability are
\begin{align}
 A_{\rm I}^{(g)}(t)&=\frac{2g^2}{\varepsilon^2+4g^2}
 \left[\cos(\Omega_{\rm I}^{(g)}t)-1\right],\\
 P_{\rm I}^{(g)}(t)&=\frac{16g^4}{(\varepsilon^2+4g^2)^2}
 \sin^4\!\left(\frac{\Omega_{\rm I}^{(g)}t}{2}\right).
\end{align}
The first maximum and flux are
\begin{equation}
 \tau_{\rm I}^{(g)}=\frac{\pi}{\sqrt{\varepsilon^2+4g^2}},
 \qquad
 \Phi_{\rm I}^{(g)}=\frac{16g^4}{\pi(\varepsilon^2+4g^2)^{3/2}}.
\end{equation}
Setting $g=1/2$ gives Eqs.~\eqref{eq:A-imag}--\eqref{eq:Phi-imag}.

\section{Krylov-space interpretation of the balanced diamond}\label{app:krylov}

The balanced case also clarifies why the condition $\cos\theta=0$ cannot be interpreted as making the shortcut invisible. To obtain a reduced description of the quantum transport dynamics, we apply the Lanczos procedure~\cite{Novo2015} starting from $\ket{l_1}=\ket{s}$, with $a=b=1/2$. For completeness, the recurrence is
\begin{align}
 \alpha_n&=\bra{l_n}H\ket{l_n},\\
 \ket{r_n}&=H\ket{l_n}-\alpha_n\ket{l_n}-\beta_{n-1}\ket{l_{n-1}},\\
 \beta_n&=\|r_n\|,
 \qquad
 \ket{l_{n+1}}=\frac{\ket{r_n}}{\beta_n}
 \quad(\beta_n>0),
 \label{eq:lanczos-recurrence}
\end{align}
with $\beta_0=0$. The recurrence closes whenever $\ket{r_n}=0$.

It is convenient to define
\begin{equation}
 c=\frac{1}{\sqrt2},
 \qquad
 \ket{M_\pm}=\frac{\ket{v}\pm\ket{w}}{\sqrt2}.
 \label{eq:krylov-cM}
\end{equation}
Direct application of the balanced Hamiltonian gives
\begin{align}
 H\ket{s}&=c\ket{M_+},\\
 H\ket{t}&=c\ket{M_+},\\
 H\ket{M_+}&=c\ket{s}+c\ket{t}+\varepsilon\cos\theta\ket{M_+}+i\varepsilon\sin\theta\ket{M_-},\\
 H\ket{M_-}&=-i\varepsilon\sin\theta\ket{M_+}-\varepsilon\cos\theta\ket{M_-}.
 \label{eq:krylov-actions}
\end{align}
Hence $\alpha_1=0$ and
\begin{equation}
 \beta_1=c,
 \qquad
 \ket{l_2}=\ket{M_+}.
 \label{eq:lanczos12}
\end{equation}
The second diagonal coefficient is
\begin{equation}
 \alpha_2=\bra{l_2}H\ket{l_2}=\varepsilon\cos\theta.
 \label{eq:alpha2}
\end{equation}
After subtracting the components already contained in the Krylov basis, the next residual is
\begin{equation}
 \ket{r_2}=c\ket{t}+i\varepsilon\sin\theta\ket{M_-},
 \label{eq:r2}
\end{equation}
with
\begin{equation}
 \beta_2=\|r_2\|=\sqrt{c^2+\varepsilon^2\sin^2\theta},
 \qquad
 \ket{l_3}=\frac{c\ket{t}+i\varepsilon\sin\theta\ket{M_-}}{\beta_2}.
 \label{eq:beta2}
\end{equation}
Thus the imaginary part of the shortcut is dynamically active already in the third Krylov vector.

\subsection{Real and purely imaginary shortcuts}

For a real shortcut, $\theta=0$, one has $\alpha_2=\varepsilon$, $\beta_2=c$, and $\ket{l_3}=\ket{t}$. The recurrence closes at the next step, and the source-rooted Krylov Hamiltonian is
\begin{equation}
 H_K^{(R)}=
 \begin{pmatrix}
 0 & c & 0\\
 c & \varepsilon & c\\
 0 & c & 0
 \end{pmatrix}.
 \label{eq:HK-real}
\end{equation}
The antisymmetric state $\ket{M_-}$ is orthogonal to this source-rooted subspace and is an eigenstate of energy $-\varepsilon$.

For the purely imaginary shortcut, $\theta=\pi/2$, the second diagonal coefficient vanishes but
\begin{equation}
 \beta_2=\sqrt{c^2+\varepsilon^2},
 \qquad
 \ket{l_3}=\frac{c\ket{t}+i\varepsilon\ket{M_-}}{\beta_2}.
 \label{eq:l3-imag}
\end{equation}
The crucial point is that, for $\varepsilon>0$, $\ket{l_3}$ is not the physical target state. Applying the Hamiltonian once more gives
\begin{equation}
 H\ket{l_3}=\beta_2\ket{l_2},
 \qquad
 \alpha_3=0,
 \qquad
 \ket{r_3}=0.
 \label{eq:imag-krylov-close}
\end{equation}
Therefore the recurrence also closes exactly in three dimensions at $\theta=\pi/2$. The correct effective Hamiltonian is
\begin{equation}
 H_K^{(I)}=
 \begin{pmatrix}
 0 & c & 0\\
 c & 0 & \beta_2\\
 0 & \beta_2 & 0
 \end{pmatrix},
 \qquad
 c=\frac{1}{\sqrt2},
 \qquad
 \beta_2=\sqrt{\frac12+\varepsilon^2}.
 \label{eq:HK-imag}
\end{equation}
The difference from the shortcut-free reference chain is therefore not an increase in Krylov dimension. Instead, the second effective coupling changes from $c$ to $\beta_2$ and the third Krylov vector ceases to coincide with the target. In particular,
\begin{equation}
 \braket{t|l_3}=\frac{c}{\beta_2},
 \label{eq:target-overlap-l3}
\end{equation}
so that the population of the end of the effective three-vertex chain is not itself the physical target probability.

This construction also recovers the exact target amplitude. Since $\Omega_{\rm I}^2=c^2+\beta_2^2=1+\varepsilon^2$, in accordance with Eq.~\eqref{eq:eigs-imag}, we obtain
\begin{equation}
 \bra{l_3}e^{-iH_K^{(I)}t}\ket{l_1}=\frac{c\beta_2}{\Omega_{\rm I}^2}\left[\cos(\Omega_{\rm I}t)-1\right].
\end{equation}
Multiplying by the target overlap in Eq.~\eqref{eq:target-overlap-l3} gives
\begin{equation}
 A_{\rm I}(t)=\frac{c^2}{\Omega_{\rm I}^2}\left[\cos(\Omega_{\rm I}t)-1\right]=\frac{\cos(\Omega_{\rm I}t)-1}{2(1+\varepsilon^2)},
\end{equation}
in agreement with Eq.~\eqref{eq:A-imag}.

\subsection{When does the balanced Krylov space become four-dimensional?}

For a generic phase, Eq.~\eqref{eq:beta2} still defines the normalized third vector. A further Lanczos step gives
\begin{equation}
 H\ket{l_3}=\beta_2\ket{l_2}-\frac{i\varepsilon^2\sin\theta\cos\theta}{\beta_2}\ket{M_-},
 \label{eq:H-l3-general}
\end{equation}
with
\begin{equation}
 \alpha_3=-\frac{\varepsilon^3\sin^2\theta\cos\theta}{\beta_2^2}.
 \label{eq:alpha3-general}
\end{equation}
After subtracting the components along $\ket{l_2}$ and $\ket{l_3}$, the norm of the remaining residual is
\begin{equation}
 \beta_3=\frac{c\varepsilon^2|\sin\theta\cos\theta|}{\beta_2^2}.
 \label{eq:beta3-general}
\end{equation}
Consequently, for $\varepsilon>0$, the source-rooted Krylov subspace of the balanced diamond is three-dimensional whenever $\sin\theta=0$ or $\cos\theta=0$, whereas a generic phase satisfying $\sin\theta\cos\theta\neq0$ leads to a four-dimensional Krylov subspace. In the absence of the shortcut ($\varepsilon=0$), $\beta_3$ vanishes independently of $\theta$, and the Krylov subspace is three-dimensional.

For $a\neq b$, the source-rooted Krylov subspace is likewise generically four-dimensional and requires a separate set of Lanczos coefficients; a three-vertex reduced chain should therefore not be used as a general representation of the asymmetric diamond.

\subsection{Dark zero mode at $\theta=\pi/2$}

The three-dimensional closure at $\theta=\pi/2$ is fully consistent with the double zero eigenvalue in Eq.~\eqref{eq:eigs-imag}. Besides the zero-energy direction contained in the source-rooted Krylov subspace, one may choose the orthogonal state
\begin{equation}
 \ket{D}=\frac{i\varepsilon\ket{t}+c\ket{M_-}}{\beta_2},
 \label{eq:dark-zero-mode}
\end{equation}
which satisfies
\begin{equation}
 H\ket{D}=0,
 \qquad
 \braket{D|s}=0,
 \qquad
 \braket{D|l_j}=0
 \quad (j=1,2,3).
\end{equation}
Thus, the full four-vertex Hamiltonian has a two-dimensional zero-energy eigenspace, one direction of which is dark to the dynamics initiated at the source and lies outside the source-rooted Krylov subspace. Consequently, this dark state does not contribute to the spectral weight of the zero-energy pole in the source--target resolvent of Eq.~\eqref{eq:Gts-imag}.

The Lanczos analysis therefore sharpens the distinction between spectral symmetry and transport restoration. In the balanced diamond with a purely imaginary shortcut, the shortcut does not enlarge the source-rooted Krylov subspace but modifies its effective coupling and geometrical structure. Consequently, for $\varepsilon>0$, the physical target
has a nonzero projection onto an inaccessible zero-energy state. The dark state itself remains unpopulated throughout the evolution initiated at the source. This geometrical restriction explains why spectral reflection symmetry alone does not guarantee perfect source--target transfer. For $\varepsilon>0$ and generic shortcut phases, or for generic hopping imbalances, the source-rooted Krylov subspace is four-dimensional.

\section{Numerical first-maximum procedure}\label{app:numerics}

\subsection{Determination of the first local maximum}

For a fixed parameter triple $(\delta,\varepsilon,\theta)$, the Hamiltonian is diagonalized numerically,
\begin{equation}
 H\ket{u_k}=\lambda_k\ket{u_k},
\end{equation}
and the source--target transition amplitude is constructed from its spectral representation,
\begin{equation}
 A(t)=\sum_k c_k e^{-i\lambda_k t},
 \qquad
 c_k=\braket{t|u_k}\braket{u_k|s},
 \label{eq:numerical-amplitude}
\end{equation}
in accordance with Eq.~\eqref{eq:spectral-amplitude}. The target probability is then obtained as $P_t(t)=|A(t)|^2$.

Rather than estimating the temporal derivative by finite differences, we evaluate it directly from the spectral representation,
\begin{equation}
 \frac{dP_t(t)}{dt}=2\operatorname{Re}\left[A^*(t)A'(t)\right],
 \label{eq:numerical-probability-derivative}
\end{equation}
where
\begin{equation}
 A'(t)=-i\sum_k\lambda_k c_k\,e^{-i\lambda_k t}.
 \label{eq:numerical-amplitude-derivative}
\end{equation}

In the original production calculations, a uniform temporal mesh with spacing $\Delta t$ is used to identify the earliest interval in which the derivative changes from positive to nonpositive values. The corresponding root of $dP_t/dt=0$ is subsequently refined using a numerical root-finding procedure. If the root-finding procedure fails to return an acceptable solution within the identified interval, a bracket-preserving bisection procedure is employed. An enhanced first-maximum detection procedure, which additionally examines local minima of the temporal derivative, is employed to assess the robustness of these calculations, as described in Appendix~\ref{app:convergence}.

The resulting time $\tau$ is taken as the numerical estimate of the first local maximum of the target probability. The corresponding probability $P_t(\tau)$ and arrival flux
\begin{equation}
 \Phi=\frac{P_t(\tau)}{\tau}
\end{equation}
are then evaluated.

No lower threshold on the peak probability is imposed. Thus, even a very small first local maximum is retained, consistently with the definition of the arrival flux introduced in the main text. If invalid first-maximum evaluations occur during the global parameter scan, the temporal window is successively doubled, up to $t_{\max}=800$, while keeping the temporal step $\Delta t$ unchanged.

\subsection{Phase optimization}

For fixed values of $\delta$ and $\varepsilon>0$, the phase optimization consists of determining the largest arrival flux over the periodic phase domain, $0\leq\theta<2\pi$. An initial uniform angular mesh containing $N_\theta$ points is constructed as
\begin{equation}
 \theta_j=\frac{2\pi j}{N_\theta},
 \qquad j=0,\ldots,N_\theta-1.
 \label{eq:numerical-phase-grid}
\end{equation}

The arrival flux is evaluated at the sampled phases, and competing local candidates for the optimum are identified. The search accounts for the periodicity of the phase variable, so that candidates near the boundaries of the angular interval are treated consistently.

Up to six competing candidates are retained and independently refined through three successive local refinement levels, using $16$ subdivisions at each level. This procedure increases the angular resolution in the vicinity of the most promising candidates without requiring an equally fine sampling of the entire phase interval.

The real-shortcut configuration ($\theta=0$) and the special phase $\theta=3\pi/2$ are also evaluated explicitly. The largest flux among the sampled and locally refined candidates and the benchmark configurations is retained as the numerical estimate of the optimized arrival flux $\Phi_{\rm opt}$.

When several initial angular resolutions are employed, their candidate searches are performed independently and the resulting candidates are subsequently combined before selecting the best flux. This multiresolution strategy reduces the dependence of the optimization on a particular initial angular mesh.

\subsection{Global parameter scan and phase locking}

The global transport landscape presented in Fig.~\ref{Fig6} is calculated on a $100\times201$ parameter grid covering
\begin{equation}
 0\leq\delta\leq0.495,
 \qquad
 0\leq\varepsilon\leq1,
\end{equation}
with uniform increments
\begin{equation}
 \Delta\delta=\Delta\varepsilon=0.005.
\end{equation}
The grid therefore comprises $20\,100$ parameter pairs.

For the standard numerical search, the initial temporal window and temporal step are
\begin{equation}
 t_{\max}=200,
 \qquad
 \Delta t=0.005,
\end{equation}
with an initial angular resolution of $N_\theta=288$.

To improve the numerical resolution in the strongly imbalanced, weak-shortcut regime, the parameter region
\begin{equation}
 \begin{aligned}
 0.440&\leq\delta\leq0.495,\\
 0.005&\leq\varepsilon\leq0.125
 \end{aligned}
\end{equation}
is investigated using the extended temporal window and finer temporal step
\begin{equation}
 t_{\max}=400,
 \qquad
 \Delta t=0.001,
\end{equation}
together with three independent initial angular resolutions,
\begin{equation}
 N_\theta\in\{144,288,576\}.
\end{equation}

The principal numerical parameters employed in the standard and refined searches are summarized in Table~\ref{tab:numerical-parameters}.

\begin{table}[htbp]
\centering
\caption{Numerical parameters employed in the  standard and refined searches for the global transport landscape in Fig.~\ref{Fig6}}
\label{tab:numerical-parameters}
\begin{tabular}{lcc}
\hline
Parameter & Standard & Refined \\
\hline
Initial temporal window, $t_{\max}$
& $200$ & $400$ \\
Temporal step, $\Delta t$
& $0.005$ & $0.001$ \\
Initial angular resolution, $N_\theta$
& $288$ & $144,288,576$ \\
Maximum number of refined candidates
& $6$ & $6$ \\
Local subdivisions
& $16$ & $16$ \\
Refinement levels
& $3$ & $3$ \\
\hline
\end{tabular}
\end{table}

To quantify the extent of the phase-locking region, we introduce the relative flux gap 
\begin{equation}
 g_{\rm lock}=\frac{\Phi_{\rm opt}-\Phi_{3\pi/2}}{\Phi_{\rm opt}},
 \label{eq:relative-locking-gap}
\end{equation}
where
\begin{equation}
 \Phi_{3\pi/2}=\Phi(\delta,\varepsilon,3\pi/2).
\end{equation}

For a positive optimized flux, a parameter pair is classified as locked to $\theta=3\pi/2$, within a prescribed relative tolerance $\zeta$, whenever 
\begin{equation}
 g_{\rm lock}\leq\zeta.
 \label{eq:numerical-locking-criterion}
\end{equation}
This criterion is based on the arrival flux rather than on the angular distance between the numerically identified optimum and the special phase. It therefore also accommodates configurations in which different phases yield numerically indistinguishable fluxes.

The locking statistics reported in the main text use $\zeta=10^{-8}$, and their sensitivity to the classification threshold is assessed by varying $\zeta$ between $10^{-10}$ and $10^{-4}$. 

Separately, for the selection of representative optimal phases, flux differences smaller than or equal to $10^{-12}+10^{-8}|\Phi_{\rm opt}|$ are regarded as numerically negligible. Whenever $\theta=3\pi/2$ satisfies this criterion, it is retained as the representative optimal phase. Otherwise, the smallest phase in $[0,2\pi)$ among the numerically equivalent optimal candidates is selected. Consequently, the phase map displays one representative optimum at each parameter pair, rather than the complete set of symmetry-related optimal phases.

For $\varepsilon=0$, the shortcut phase is physically irrelevant and $\theta_{\rm opt}$ is therefore left undefined. The phase map and locking statistics consequently contain $20\,000$ parameter pairs, whereas the optimized-flux and relative-enhancement maps contain all $20\,100$ parameter pairs.

Finally, piecewise-constant interpolation is used for the optimal-phase map in Fig.~\ref{Fig6}(b) to avoid generating artificial intermediate phases between neighboring sampled values. Linear interpolation is retained for the scalar transport maps.

\subsection{Numerical limitations}

The first-maximum selection rule introduces a particular difficulty into the phase optimization. Although the target probability is a smooth function of time and phase, the selected first-maximum time $\tau(\theta)$ need not vary continuously with $\theta$.

In particular, when a local maximum and a neighboring local minimum coalesce, the disappearance of the earlier maximum can cause the first-maximum selection to switch to a later temporal branch. Such changes can produce discontinuities in both $\tau(\theta)$ and $\Phi(\theta)$, as illustrated in Fig.~\ref{Fig5}.

A finite temporal mesh may fail to resolve closely spaced temporal extrema, especially near such transitions. Similarly, a finite angular mesh may fail to identify narrow regions of enhanced arrival flux.

The multiresolution search therefore provides a numerical estimate of the global optimum by retaining the largest flux among the evaluated and locally refined phase candidates. Although the use of competing candidates, successive local refinements, and multiple initial angular resolutions improves the robustness of the numerical search, it does not constitute a mathematical guarantee that every global maximizing phase has been identified.

Particular numerical care is consequently required near transitions between temporal branches, where convergence with respect to both the temporal step and the angular resolution must be examined.

\subsection{Numerical convergence and robustness}\label{app:convergence}

The robustness of the numerical results was assessed through temporal and angular convergence tests, independent first-maximum calculations near temporal bifurcations, and a systematic audit of the data underlying Fig.~\ref{Fig6}.

Temporal convergence was investigated for six representative fixed-phase configurations using the temporal steps
\begin{equation}
 \Delta t\in
 \{0.02,0.01,0.005,0.002,0.001,0.0005,0.0001\}.
\end{equation}
These configurations include both early and late first local maxima, with arrival times ranging from approximately $2.5$ to $118$. All $42$ evaluations exhibit consistent temporal branch selection, with absolute differences below $4.1\times10^{-11}$ in the arrival time and $10^{-13}$ in the arrival flux between the original and enhanced detection procedures.

Particular attention was devoted to the bifurcation described by Eq.~\eqref{eq:temporal-fold}. Near such a transition, a closely spaced maximum--minimum pair may escape detection by a sign-change search on a finite temporal mesh. To address this difficulty, an enhanced procedure was implemented that examines local minima of $dP_t/dt$ by locating negative-to-positive sign changes of $d^2P_t/dt^2$. Whenever such a minimum lies below zero while the derivative is positive at an earlier time within the same interval, the preceding zero of $dP_t/dt$ is bracketed and refined. Near-degenerate cases are additionally examined using higher-precision matrix-exponential calculations, and numerically unresolved tangencies are explicitly flagged. 

For $(\delta,\varepsilon)=(0.45,0.10)$, the two procedures were compared against independent calculations performed
with $50$-digit working precision at phase offsets
\begin{equation}
 \frac{\theta-\theta_c}{\pi}
 \in\{\pm10^{-5},\pm10^{-6},\ldots,\pm10^{-10}\},
\end{equation}
using the seven temporal steps specified above. The enhanced procedure correctly identifies the first-maximum branch in all $84$ tests, including $18$ configurations in which the original sign-change procedure selects a later maximum.

Angular convergence was investigated for the four parameter pairs
\begin{equation}
 (\delta,\varepsilon)\in
 \{(0.10,0.50),(0.05,0.90),
 (0.45,0.10),(0.495,0.01)\},
\end{equation}
using $\Delta t=0.001$ and initial angular resolutions
\begin{equation}
 N_\theta\in\{72,144,288,576,1152\}.
\end{equation}
For each parameter pair, the spread of the resulting optimized flux estimates, relative to the largest estimate, remains below $0.03\%$. In the strongly imbalanced, weak-shortcut regime, however, different angular resolutions can select competing temporal branches with nearly identical fluxes but distinct arrival times and representative optimal phases. This observation supports the use of the multiresolution search described above.

For the two most sensitive parameter pairs, $(0.45,0.10)$ and $(0.495,0.01)$, the multiresolution optimization with $N_\theta\in\{144,288,576\}$ yields consistent results for $\Delta t=0.005$ and $0.001$. Additional local refinement near temporal branch transitions increases the original optimized flux estimates by only approximately $0.00086\%$ and $0.00453\%$, respectively. Selective reoptimization of nine parameter pairs, including points near the locking and Braess-regime boundaries, preserves their original numerical classifications.

Finally, all $20\,000$ parameter pairs with $\varepsilon>0$ used in Fig.~\ref{Fig6} were audited with the enhanced first-maximum detection procedure. For each pair, the flux was reevaluated at the stored representative optimal phase, at $\theta=3\pi/2$, and at $\theta=0$, together with the corresponding shortcut-free reference flux.

The maximum relative difference between the flux evaluated at the stored representative phase and the original optimized flux estimate is below $9.8\times10^{-9}$. The corresponding maximum relative differences for the flux at $\theta=3\pi/2$ and for $\eta_{\rm B}$ are below $5.1\times10^{-13}$ and $8.7\times10^{-13}$, respectively. Reconstructing $\eta_{\rm T}$ from the largest of the reevaluated candidate fluxes yields a maximum relative difference below $9.8\times10^{-9}$. No unresolved evaluations or changes in the numerical Braess-regime classification are found.

The phase-locking classification at $\zeta=10^{-8}$ is preserved at every sampled parameter pair, reproducing the original fraction of $79.28\%$. These results support the numerical robustness of the transport maps and their associated physical interpretation. Although the audit does not constitute a new global optimization at every parameter pair, its combination with the temporal convergence tests, angular convergence tests, and selective reoptimization provides strong evidence for the stability of the reported numerical results.

The main numerical results reported in this work were independently cross-checked using Wolfram Mathematica and Python, yielding consistent results within the numerical accuracy of the respective implementations. ChatGPT (OpenAI) was used to assist in manuscript revision and in the development of auxiliary numerical validation routines. All resulting material was reviewed and validated by the authors, who take full responsibility for the scientific content and conclusions of the manuscript.

\section*{Statements and Declarations}

\subsection*{Funding}
The authors received no specific funding for this work.

\subsection*{Competing interests}
The authors declare no competing interests.

\subsection*{Author contributions}
R.O.P. performed the initial analytical and numerical investigation. E.P.M.A. supervised the study and contributed to the conceptual development and analysis. Both authors contributed to the preparation and revision of the manuscript and approved its final version.

\subsection*{Data availability}
The numerical data underlying the figures presented in this study can be reproduced using the Hamiltonian and numerical procedures described in the manuscript and are available from the corresponding author upon reasonable request.

\end{document}